%% file: main.tex
\documentclass[11pt]{article}
\usepackage[utf8]{inputenc}
\usepackage[dvips,letterpaper,margin=1.0in]{geometry}
\usepackage{sty}
\hypersetup{hidelinks}

\usepackage{tikz}
\usetikzlibrary{calc,positioning}

\title{Low-Degree Upper Bounds in Statistical Testing}

\usepackage{authblk}
\author{Alan Buckser\thanks{Email: \textit{abuckser@ucdavis.edu}.} }
\author{Alexander S.\ Wein\thanks{Email: \textit{aswein@ucdavis.edu}. Partially supported by a Sloan Research Fellowship and NSF CAREER Award CCF-2338091. This work was supported in part by a grant of access to OpenAI models through the ChatGPT for Academic Researchers program.}}

\affil{University of California, Davis}

\date{}

\begin{document}

\maketitle

\begin{abstract}
Lower bounds against low-degree polynomials have emerged as a useful form of unconditional computational hardness in high-dimensional statistics. Such lower bounds are most meaningful when complemented by matching low-degree upper bounds, which show that the class of low-degree polynomials is powerful enough to capture the best known algorithmic results. In this work we establish a few low-degree upper bounds that have been missing from the literature. Crucially, our upper bounds show success in the sense of \emph{strong separation}, the same notion of success commonly used in the lower bounds. First, in the classical \emph{planted clique} model, we show that polynomials of degree $O(\log^2 n)$ achieve strong separation even in the ``hard'' regime, by implementing an exhaustive search procedure. Second, we show that any successful spectral test (i.e., a test based on the leading eigenvalue of a matrix, subject to certain technical conditions) implies a logarithmic-degree polynomial that achieves strong separation.

The main text is adapted from the undergraduate thesis of Alan Buckser, completed in Spring 2026. We include additional appendices with AI-assisted proofs that resolve a number of questions posed in the thesis, giving low-degree upper bounds for planted clique, sparse PCA, and tensor PCA, covering a broad spectrum of different runtimes.
\end{abstract}

\newpage
\tableofcontents

\newpage

\input{intro}

\section{Main Results}

We now state the results presented in the main body of the paper. The additional AI-assisted results are summarized in \cref{sec:contributions} above, with the full details deferred to the appendices.

\subsection{Planted Clique in the Hard Regime}

We formally define the null and planted distributions for the planted clique problem.

\begin{definition}[Null distribution for planted clique]\label{null-defn}
We define our null distribution, $\QQ$, to be the Erd\H{o}s--R\'{e}nyi random graph $G(n,1/2)$. That is, there are $n$ nodes and each pair of nodes is connected by an edge with probability $1/2$, independently.
\end{definition}

\begin{definition}[Planted distribution for planted clique]\label{planted-defn}
We define our planted distribution, $\PP$, on $n$-node graphs $G=(V,E)$ as follows. First, a subset of nodes $C\subseteq V$ is chosen uniformly at random with $|C|=k$ for a parameter $k$. Then every edge between $c_1,c_2\in C$ exists deterministically (i.e., with probability 1) and every other edge exists with probability $1/2$, independently (conditional on $C$).
\end{definition}

When considering a polynomial whose input is a random graph, we encode the input using variables $A_{ij} \in \{0,1\}$ for $1 \le i < j \le n$, i.e., the entries of the adjacency matrix. We now define our polynomial for planted clique. The polynomial will simply count smaller cliques of some size $k' \le k$.

\begin{definition}[Polynomial for planted clique]\label{poly-defn}
Define $f_{k'}(A)$ for the adjacency matrix $A$ of a graph to be the number of cliques with $k'$ nodes. Formally,
\[ f_{k'}(A) := \sum_{S \subseteq [n] \,:\, |S|=k'}\prod_{i, j \in S \,:\, i < j}A_{ij}. \]
\end{definition}

\begin{theorem}[Main theorem for planted clique]\label{main-result}
    The polynomial $f_{k'}(A)$, as defined above and with $k'=4\lceil\log_2(n)\rceil$, strongly separates (\Cref{strong-sep}) the distributions $\PP$ and $\QQ$, also defined above, when $k\geq (4 \lceil \log_2(n) \rceil)^2$. Note that $f_{k'}$ has degree $\binom{k'}{2} = O(\log^2 n)$.
\end{theorem}

It is well known that \emph{thresholding} this polynomial will achieve strong detection, but as emphasized in the introduction, our goal is \emph{strong separation}, which is more involved to prove.

We remark that \emph{signed} subgraph counts are often convenient for low-degree analysis. In our case, this would mean the same polynomial $f_{k'}(A)$ but where $A_{ij}$ takes values in $\{\pm 1\}$. This turns out not to work for our purposes. It is important to use the unsigned count.

\subsection{Spectral Methods}

This next result applies in a generic setting where we have some matrix whose leading eigenvalue achieves strong detection. Among other technical conditions, we will assume a spectral gap in the planted case, where there is a single ``signal'' eigenvalue whose magnitude is $1+\Omega(1)$ times larger than the next largest eigenvalue. This situation occurs, for instance, in rank-1 spiked matrix models (see~\cite{miolane-survey}).

\begin{definition}[Degree-$d$ product measure with parameter $\nu$]\label{deg-d-product-measure}
    Let $X_1,\dots,X_t$ be independent random variables each distributed as $\mathcal{N}(0,1)$ or $\operatorname{Ber}(p_i)$ with $\min(p_i,1-p_i) \ge \nu$. We define a \emph{degree-$d$ product measure with parameter $\nu$} to be the distribution of any $Y\in\RR^N$ such that each entry $Y_\alpha$ is a polynomial in $\{X_i\}$ of degree $\leq d$.
\end{definition}

\begin{remark}
    Note that this will also work for Rademacher random variables since they are a degree-1 transformation of Bernoulli random variables.
\end{remark}

\begin{theorem}[Main theorem for spectral methods]\label{spectral-main-thm}

    Let $M=M(Y)\in\RR[Y]^{m\times m}$ be a symmetric matrix, where each $M_{ij}$ is a polynomial of degree $\leq D$ in $\{Y_\alpha\}$, and let $Y\in\RR^N$ be drawn either $Y\sim\QQ$ or $Y\sim\PP$, where $\QQ = \QQ_n$ and $\PP = \PP_n$ are degree-$d$ product measures with some parameter $\nu\in(0,1/2]$. Assume an asymptotic regime where $n \to \infty$, $m = m_n \to \infty$, but $\nu$, $d$, and $D$ are constant. Furthermore, suppose the following conditions hold for all sufficiently large $n$:

    \begin{itemize}
        \item Let $\Delta_0$ and $\Delta_1$ be some constant parameters satisfying $\Delta_0\in(0,1)$ and $0<\Delta_1<\left(\frac{1-\Delta_0}{24e}\right)^{6}$.
        \item With probability $\ge P$ over $Y\sim\QQ$, all eigenvalues of $M$ are in the range $\lambda_i(M)\in[-\Delta_0,\Delta_0]$.
        \item With probability $\ge P$ over $Y\sim\PP$, the maximum eigenvalue satisfies $\lambda_1(M)\in[1-\Delta_1,1+\Delta_1]$ and all remaining eigenvalues are in the range $\lambda_i(M)\in[-\Delta_0,\Delta_0]$ for $i\neq1$.
        \item $P\ge 1-\frac{1}{2}\left(\frac{\nu}{9}\right)^{\frac{8dD}{1-\Delta_0}\log m}$.
    \end{itemize}

    \noindent Then there exists a polynomial of degree $\le\frac{8D}{1-\Delta_0}\log m$ that strongly separates $\PP$ and $\QQ$.

\end{theorem}

Note that if $d$ and $D$ are constant, the required probability of the eigenvalues failing to be properly distributed is $\Theta(c^{\log m})$ for a constant $c\in(0,1)$, whereas this probability would commonly be $O(c^m)$ in the analysis of spectral methods, so the probability requirement is not very strict.

\paragraph{Application: planted clique.}

As one application of \Cref{spectral-main-thm}, consider the planted clique setup as above with $n$ nodes, but this time in the regime where the planted clique size is $k\ge O(\sqrt{n})$.

\begin{corollary}\label{mini-application}
    In the planted clique problem (see \Cref{null-defn} and \Cref{planted-defn}) where the number of nodes $n$ grows asymptotically and the clique size $k$ satisfies $k>c\sqrt{n}$ for some absolute constant $c<7\cdot 10^{11}$, there is a polynomial of degree $O(\log n)$ that strongly separates the planted and null distributions.
\end{corollary}

Note that this only holds in the ``easy'' regime where $k \ge O(\sqrt{n})$, unlike the result in \Cref{main-result}, but here the polynomial has degree $O(\log n)$ instead of $O(\log^2 n)$. As mentioned in \Cref{sec:contributions}, our conclusion for planted clique was known already~\cite{yu2025counting} (even for arbitrary $c > 0$~\cite{kunisky2027improved}) but we present it here as a consequence of our general spectral theorem.

\paragraph{Application: spiked Wigner.}

As another application of \Cref{spectral-main-thm}, consider the following planted spike model.

\begin{definition}\label{wigner-definition}
    Let $W\in\RR^{n\times n}$ be a symmetric Gaussian Wigner random matrix with diagonal entries i.i.d.\ $W_{ii}\sim\mathcal{N}(0,2)$ and off-diagonal entries independent (up to symmetry), identically drawn $W_{ij}=W_{ji}\sim\mathcal{N}(0,1)$.

    Define the null distribution $\mathbb{Q}$ to be $\frac{1}{\sqrt{n}}W$ and define the planted distribution $\mathbb{P}$ to be $\frac{1}{\sqrt{n}}W+\beta xx^\intercal$ for some constant signal-to-noise ratio $\beta > 0$ and a signal vector $x$ drawn from an arbitrary prior distribution over the unit sphere $S^{n-1}$, independently of $W$. These two distributions together define the spiked Wigner model.
\end{definition}

\begin{corollary}\label{wigner-theorem}
    In the spiked Wigner model (see \Cref{wigner-definition}) where $\beta>1$ is fixed as $n\to\infty$, there is a polynomial of degree $O(\log n)$ that strongly separates the null and planted distributions.
\end{corollary}

Here, $\beta=1$ is precisely the ``BBP'' threshold, above which the leading eigenvalue achieves strong detection~\cite{maida2007large,capitaine2009largest} (see also~\cite{BBP,peche2006largest,feral2007largest}). Below the BBP threshold, it has been shown for various choices of the distribution of $x$ that no low-degree polynomial can achieve strong separation, e.g.~\cite{ld-notes,subexp-sparse}.

\section{Proof for Planted Clique in the Hard Regime}

We need to bound the first two moments of $f = f_{k'}$ under both distributions.

\subsection{Expectation Under Null}

\begin{lemma}\label{null-exp}
The expectation of $f$ under the null distribution is $\Ex_\QQ{f}=\binom{n}{k'}\left(\frac{1}{2}\right)^{\binom{k'}{2}}.$
\end{lemma}

\begin{proof}

We can directly calculate the expectation of $f$ under the null distribution using linearity: letting $I(S)$ denote the indicator that a subset $S$ of nodes forms a clique,

\begin{align*}
\Ex_\QQ(f)&=\Ex_\QQ\left[\sum_{\substack{S\subseteq V,\\|S|=k'}}I(S)\right]\\
        &=\sum_{\substack{S\subseteq V,\\|S|=k'}}\Ex_\QQ\left[ I(S)\right]\\
        &=\binom{n}{k'}\QQ(S\text{ is a clique})\\
        &=\binom{n}{k'}\left(\frac{1}{2}\right)^{\binom{k'}{2}}.
\end{align*}
\end{proof}

\subsection{Expectation Under Planted}

\begin{lemma}\label{planted-exp}
The expectation of $f$ under the planted distribution satisfies
\[ \Ex_\PP{f}\geq\binom{k}{k'}+\left(\binom{n}{k'}-\binom{k}{k'}\right)\left(\frac{1}{2}\right)^{\binom{k'}{2}}. \]
\end{lemma}

\begin{proof}

We calculate the expectation under the planted distribution $\PP$ similarly, although we lower-bound the probability of potential cliques that overlap partially with the planted clique $C$ by the probability of cliques that do not overlap with $C$:

\begin{align*}
    \Ex_\PP(f)&=\Ex_\PP\left[\sum_{\substack{S\subseteq V,\\|S|=k'}}I(S)\right]\\
            &=\sum_{\ell=0}^{k'}\sum_{\substack{S\subseteq V,\\|S|=k',\\|S\cap C|=\ell}}\Ex_\PP \left[I(S)\right]\\
            &=\sum_{\ell=0}^{k'}\binom{n-k}{k'-\ell}\binom{k}{\ell}\PP(S \text{ is a clique}\mid \ell=|S\cap C|)\\
            &=\sum_{\ell=0}^{k'}\binom{n-k}{k'-\ell}\binom{k}{\ell}\left(\frac{1}{2}\right)^{\binom{k'}{2}-\binom{\ell}{2}}\\
            &=\binom{k}{k'}+\sum_{\ell=0}^{k'-1}\binom{n-k}{k'-\ell}\binom{k}{\ell}\left(\frac{1}{2}\right)^{\binom{k'}{2}-\binom{\ell}{2}}\\
            &\geq\binom{k}{k'}+\left(\binom{n}{k'}-\binom{k}{k'}\right)\left(\frac{1}{2}\right)^{\binom{k'}{2}}.
\end{align*}

\end{proof}

We now have the difference of expectations
\begin{equation}\label{diff-exp}
|\EE_\PP(f)-\EE_\QQ(f)| \geq \binom{k}{k'}\left[1-\left(\frac{1}{2}\right)^{\binom{k'}{2}}\right] \geq \frac{1}{2}\binom{k}{k'}.
\end{equation}

\subsection{Log Convexity}

Here we introduce a lemma that will be used several times when bounding the variance of both distributions. This is a discrete analogue to the maximization of a convex function on a bounded interval.

\begin{lemma}\label{log-convexity}
    Suppose we have a function $f(x)$ defined on an integer interval $I=\{a,a+1,\dots,b\}$ that takes strictly positive values on that interval, and consider the ratios $g(x)=\frac{f(x+1)}{f(x)}$ defined on $J=\{a,\dots,b-1\}$. If $\frac{g(x+1)}{g(x)}\ge 1$ for all $x\in K:=\{a,\dots,b-2\}$, then \[\max_{x \in I} f(x) \in \{f(a),f(b)\}.\]
\end{lemma}

\begin{proof}
    Since $\frac{g(x+1)}{g(x)}\geq1$, we have $g(x+1)\geq g(x)$, so $g(x)$ is nondecreasing. Then either $g(x)\leq1$ for all $x\in J$, $g(x)>1$ for all $x\in J$, or for some $X\in J$ we have that $g(x)\leq 1$ for $x\leq X$ and $g(x)>1$ for $x>X$. In the first two cases, $f$ is either monotonically decreasing or monotonically increasing, and so clearly $f$ is maximized at $a$ and $b$ respectively. In the third case, $f$ is decreasing on the interval $\{a,\dots,X\}$ and increasing on the interval $\{X+1,\dots,b\}$, so $f$ is maximized at $a$ over the first interval and $b$ over the second. Then the maximum of $f$ over $\{a,\dots,b\}=\{a,\dots,X\}\cup\{X+1,\dots,b\}$ equals the maximum of the subintervals' maxima, so the maximum of $f$ is either $f(a)$ or $f(b)$ as desired.
\end{proof}

\subsection{Variance Under Null}

\begin{lemma}\label{null-variance}
    Under the same conditions as \Cref{main-result}, we have \[\sqrt{\Vop_{A\sim \QQ}[f(A)]}=o\left(\left|\Ex_{A\sim \PP}[f(A)]-\Ex_{A\sim \QQ}[f(A)]\right|\right).\]
\end{lemma}

\begin{proof}

We begin by finding the second moment of $f$ under the null distribution, and use this to upper-bound the variance:

\begin{align*}
    \Ex_\QQ(f^2)&=\Ex_\QQ\left[\sum_{\substack{S_1\subseteq V,\\|S_1|=k'}}\sum_{\substack{S_2\subseteq V,\\|S_2|=k'}} I(S_1)I(S_2)\right]\\
             &=\Ex_\QQ\left[\sum_{|S_1|=k'}\sum_{\ell=0}^{k'}\sum_{\substack{|S_2|=k',\\|S_1\cap S_2|=\ell}}I(S_1)I(S_2)\right]\\
             &=\sum_{|S_1|=k'}\sum_{\ell=0}^{k'}\sum_{\substack{|S_2|=k',\\|S_1\cap S_2|=\ell}}\Ex_\QQ\left[I(S_1)I(S_2)\right]\\
             &=\sum_{|S_1|=k'}\sum_{\ell=0}^{k'}\sum_{\substack{|S_2|=k',\\|S_1\cap S_2|=\ell}}\QQ(S_1,S_2\text{ both cliques})\\
             &=\sum_{|S_1|=k'}\sum_{\ell=0}^{k'}\sum_{\substack{|S_2|=k',\\|S_1\cap S_2|=\ell}}\left(\frac{1}{2}\right)^{2\binom{k'}{2}-\binom{\ell}{2}}\\
                 &=\binom{n}{k'}\sum_{\ell=0}^{k'}\binom{n-k'}{k'-\ell}\binom{k'}{\ell}\left(\frac{1}{2}\right)^{2\binom{k'}{2}-\binom{\ell}{2}}\\
                 &\leq \binom{n}{k'}\sum_{\ell=0}^{k'}\binom{n}{k'-\ell}\binom{k'}{\ell}\left(\frac{1}{2}\right)^{2\binom{k'}{2}-\binom{\ell}{2}}\\
                 &=(\Ex_\QQ f)^2+\binom{n}{k'}\sum_{\ell=1}^{k'}\binom{n}{k'-\ell}\binom{k'}{\ell}\left(\frac{1}{2}\right)^{2\binom{k'}{2}-\binom{\ell}{2}}.\\
\intertext{We conclude}
    \Var_\QQ(f) &\leq\binom{n}{k'}\sum_{\ell=1}^{k'}\binom{n}{k'-\ell}\binom{k'}{\ell}\left(\frac{1}{2}\right)^{2\binom{k'}{2}-\binom{\ell}{2}}.
\end{align*}

Define $g(\ell)=\binom{n}{k'-\ell}\binom{k'}{\ell}(2)^{\binom{\ell}{2}}$ on domain $\ell\in[k']$, so $\Var_\QQ(f) \le \binom{n}{k'}\sum_{\ell=1}^{k'}\left(\frac{1}{2}\right)^{2\binom{k'}{2}}g(\ell)$. We want an upper bound, so it suffices to find the value of $\ell\in[k']$ that maximizes $g(\ell)$.

Consider $\frac{g(\ell+1)}{g(\ell)}=\frac{(k'-\ell)^2}{(n-k'+\ell+1)(\ell+1)}2^{\ell}=:h(\ell)$, where now $h$ is defined for $\ell\in[k'-1]$. We ideally want to show that $h(\ell+1)\geq h(\ell)$ (or equivalently $\frac{h(\ell+1)}{h(\ell)}\geq1$) to use \Cref{log-convexity}, and we have that $\frac{h(\ell+1)}{h(\ell)}=2\frac{(k'-\ell-1)^2}{(k'-\ell)^2}\frac{\ell+1}{\ell+2}\frac{(n-k'+\ell+1)}{n-k'+\ell+2}$. Note that each of these four (counting the square twice) fractions is of the form $\frac{x}{x+1}$, so it will suffice to find for what $x$ it holds that $\frac{x}{x+1}\geq\frac{1}{\sqrt[4]{2}}$. This is true when $x\geq\frac{1}{\sqrt[4]{2}-1}\approx 5.3$, so $\frac{h(\ell+1)}{h(\ell)}\geq 1$ when $(k'-\ell-1),(\ell+1),(n-k'+\ell+1)\geq6$. Since we are working in the range where $1\leq\ell\leq k'=4\lceil\log_2(n)\rceil$ and $n \to \infty$,
the third term is always large enough, and the first two are large enough except when $\ell<5$ or $\ell>k'-7$.

Now we can use \Cref{log-convexity} on $g(\ell)$ for $\ell\in\{5,6,\dots,k'-8,k'-7\}$, so for that domain $g(\ell)$ is maximized at either $\ell=5$ or at $\ell=k'-7$. However, when $\ell<5$, $h(\ell)<\frac{1}{\sqrt{n}}<1$, so $g(1)\geq g(2)\geq\dots\geq g(5)$. Similarly, when $k'-7 \leq \ell < k'$, $h(\ell)>\frac{1}{4n\lceil\log_2(n)\rceil}2^{4\lceil\log_2(n)\rceil-7}\geq\frac{1}{4n(\log_2(n)+1)}2^{4\log_2(n)-7}=\frac{n^3}{2^9(\log_2(n)+1)}>1$, so $g(k'-7)\leq g(k'-6)\leq\dots\leq g(k')$.

Now we only need to compare $g(1)$ and $g(k')$, so we look at whether $\frac{g(k')}{g(1)}\overset{?}{\geq}1$. To do this, we write $\frac{g(k')}{g(1)}$ as a telescoping product, noting that $h(\ell)\geq\frac{2^\ell}{nk'}$:

\begin{align*}
    \frac{g(k')}{g(1)}&=\prod_{\ell=1}^{k'-1}h(\ell)\\
                      &\geq\prod_{\ell=1}^{k'-1}\frac{2^{\ell}}{nk'}\\
                      &=\left(\frac{1}{nk'}\right)^{k'-1}2^{\sum_{\ell=1}^{k'-1}\ell}\\
                      &=\left(\frac{1}{nk'}\right)^{k'-1}2^{\frac{k'(k'-1)}{2}}\\
                      &=\left(\frac{1}{nk'}\right)^{k'-1}2^{\frac{4\lceil\log_2(n)\rceil(k'-1)}{2}}\\
                      &\geq\left(\frac{1}{nk'}\right)^{k'-1}2^{2\log_2(n)(k'-1)}\\
                      &=\left(\frac{1}{nk'}\right)^{k'-1}(n^2)^{k'-1}\\
                      &=\left(\frac{n}{k'}\right)^{k'-1}\\
                      &>1.
\end{align*}

Then $\max_{1\leq\ell\leq k'}g(\ell)=g(k')$, so we have

\begin{align*}
    \Var_\QQ(f)&\leq\binom{n}{k'}(k')\left(\frac{1}{2}\right)^{2\binom{k'}{2}}g(k')\\
          &=\binom{n}{k'}(k')\binom{n}{0}\binom{k'}{k'}\left(\frac{1}{2}\right)^{2\binom{k'}{2}-\binom{k'}{2}}\\
          &=\binom{n}{k'}k'\frac{1}{2}^{\binom{k'}{2}}\\
          &\leq k'\left(\frac{ne}{k'}\right)^{k'}\frac{1}{2}^{\binom{k'}{2}}\\
          &=k'\left(\frac{ne}{k'}2^{-(k'-1)/2}\right)^{k'}\\
          &\leq k'\left(\frac{ne}{k'}\frac{\sqrt{2}}{n^2}\right)^{k'}\\
          &=k'\left(\frac{\sqrt{2}e}{nk'}\right)^{k'}.
\end{align*}

From~\eqref{diff-exp}, the difference of expectations is $\geq\frac{1}{2}\binom{k}{k'}$, and the square root of the variance is $\leq\sqrt{k'\left(\frac{\sqrt{2}e}{nk'}\right)^{k'}}$, so since $\sqrt{k'\left(\frac{\sqrt{2}e}{nk'}\right)^{k'}}\ll \frac{1}{(k')^{k'}}\ll\left(\frac{k}{k'}\right)^{k'}\le \binom{k}{k'}$, we have that $\sqrt{k'\left(\frac{\sqrt{2}e}{nk'}\right)^{k'}}=o\left(\frac{1}{2}\binom{k}{k'}\right)$, the variance of the null distribution satisfies the desired separability condition.
\end{proof}

\subsection{Variance Under Planted}

\begin{lemma}\label{planted-variance}
    Under the same conditions as \Cref{main-result}, we have \[\sqrt{\Vop_{A\sim \PP}[f(A)]}=o\left(\left|\Ex_{A\sim \PP}[f(A)]-\Ex_{A\sim \QQ}[f(A)]\right|\right).\]
\end{lemma}

As before, we have

\begin{align*}
    \Ex_\PP(f^2)&=\Ex_\PP\left[\sum_{\substack{S_1\subseteq V,\\|S_1|=k'}}\sum_{\substack{S_2\subseteq V,\\|S_2|=k'}} I(S_1)I(S_2)\right]\\
                 &=\sum_{\substack{S_1\subseteq V,\\|S_1|=k'}}\sum_{\substack{S_2\subseteq V,\\|S_2|=k'}}\Ex_\PP\left[ I(S_1)I(S_2)\right].
\end{align*}

However, the variance in the planted case is more complicated than the null case, because when computing the sums of products of indicator variables for all pairs of node subsets, to identify matching configurations with the same probabilities, we must consider both the size of the intersection of the two subsets and how many nodes in each subset and their intersection are planted. To do this, we condition on the planted clique, and complete the remaining variance calculations with an arbitrary fixed clique. Note that this will not change the moments of the polynomial since it is independent of the location of the clique (and in fact invariant under any permutation of the nodes).

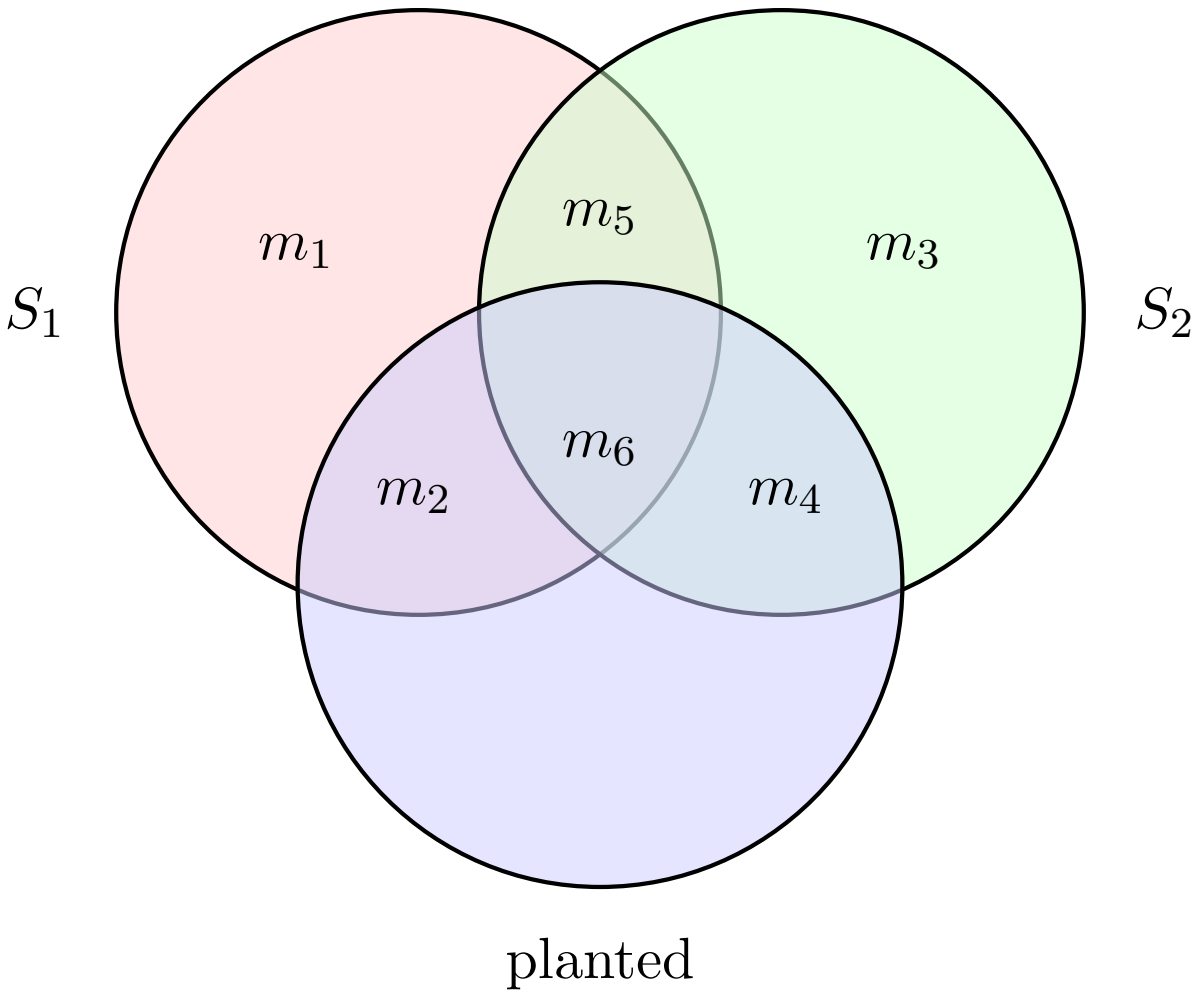
\begin{figure}[ht]
\centering
\begin{tikzpicture}[scale=2]

\pgfmathsetmacro{\rad}{1}
\pgfmathsetmacro{\gap}{0.10}

\coordinate (A) at (0,0);
\coordinate (B) at (1.2,0);
\coordinate (C) at (0.6,-0.9);

\draw[thick, fill=red!20,   fill opacity=0.5] (A) circle (\rad);
\draw[thick, fill=green!20, fill opacity=0.5] (B) circle (\rad);
\draw[thick, fill=blue!20,  fill opacity=0.5] (C) circle (\rad);

\node[anchor=east]  at ($ (A) - ( {\rad+\gap},0) $) {$S_1$};
\node[anchor=west]  at ($ (B) + ( {\rad+\gap},0) $) {$S_2$};
\node[anchor=north] at ($ (C) - (0, {\rad+\gap}) $) {planted};

\coordinate (ABmid) at ($ (A)!0.5!(B) $);
\coordinate (ACmid) at ($ (A)!0.5!(C) $);
\coordinate (BCmid) at ($ (B)!0.5!(C) $);

\node at ($(A)!-0.45!(BCmid)$) {$m_1$};
\node at ($(B)!-0.45!(ACmid)$) {$m_3$};

\node at ($(ABmid)!-0.35!(C)$) {$m_5$};

\node at ($(ACmid)!-0.35!(B)$) {$m_2$};
\node at ($(BCmid)!-0.35!(A)$) {$m_4$};

\coordinate (ABthird) at ($(A)!0.5!(B)$);
\node at ($(ABthird)!0.5!(C)$) {$m_6$};
\end{tikzpicture}
\caption{Intersections of $S_1,S_2$ with the planted clique.}
\label{venn}
\end{figure}

Call the intersection size $|S_1\cap S_2|=\ell_0$, the number of nodes in $S_1$ but not $S_2$ and vice versa that are planted $\ell_1$ and $\ell_2$ respectively, and the number of nodes in $S_1\cap S_2$ that are planted $\ell_3$. Also define $m_1,\ldots,m_6$ as shown in \Cref{venn}. For ease of notation, denote
\[ \vec{\ell}=\begin{pmatrix}\ell_0\\\ell_1\\\ell_2\\\ell_3\end{pmatrix} \qquad \text{and} \qquad \vec{m}=\begin{pmatrix}m_1\\m_2\\m_3\\m_4\\m_5\\m_6\end{pmatrix}. \]

Note that since $|S_1|=|S_2|=k '$, $m_1$ through $m_6$ are fully determined by the values of $\ell_0,\ell_1,\ell_2,\ell_3$. Specifically,

\begin{align*}
    m_1&=k'-\ell_0-\ell_1\\
    m_2&=\ell_1\\
    m_3&=k '-\ell_0-\ell_2\\
    m_4&=\ell_2\\
    m_5&=\ell_0-\ell_3\\
    m_6&=\ell_3.
\end{align*}

The expectations for $I(S_1)$ and $I(S_2)$ individually are $\left(\frac{1}{2}\right)^{\text{\# edges between not-both-planted nodes}}$, so they are $\left(\frac{1}{2}\right)^{\binom{k '}{2}-\binom{m_2+m_6}{2}}$ and $\left(\frac{1}{2}\right)^{\binom{k '}{2}-\binom{m_4+m_6}{2}}$ respectively.
However, for the variance, we need to consider only the $S_1,S_2$ which share at least one edge since if they share no edges, $I(S_1)$ and $I(S_2)$ are independent, and so their contribution to the variance is $0$. See~\cite[Corollary~4.3.3]{prob-method} for a similar technique. This gives us
\[\Vop_\PP(f)\leq\Ex_\PP\left[\sum_{S_1,S_2\text{ not independent}}I(S_1)I(S_2)\right].\]
This has two consequences: first, we are counting the probabilities of the nodes in $S_1\cap S_2$ twice; second, it restricts the values of $\vec{\ell}$ we sum over. To fix the former, we simply must multiply the probability by $\left(\frac{1}{2}\right)^{-\binom{\ell_0}{2}+\binom{m_6}{2}}$.
For any given $\vec{\ell}$ (or equivalently, $\vec{m}$), the probability that $S_1$ and $S_2$ are both cliques is
\begin{align*}
    \Pr(\vec{\ell}):=&\Ex_\PP\left[I(S_1)I(S_2)\right]\\
                   =&\left(\frac{1}{2}\right)^{\binom{k '}{2}-\binom{m_2+m_6}{2}}\cdot\left(\frac{1}{2}\right)^{\binom{k '}{2}-\binom{m_4+m_6}{2}}\cdot\left(\frac{1}{2}\right)^{-\binom{\ell_0}{2}+\binom{m_6}{2}}\\
                   =&\left(\frac{1}{2}\right)^{2\binom{k '}{2}-\binom{m_2+m_6}{2}-\binom{m_4+m_6}{2}-\binom{\ell_0}{2}+\binom{m_6}{2}}.
\end{align*}

Next we need to count the number of $(S_1,S_2)$ pairs of a given ``type'' $\vec{\ell}$ (or equivalently, $\vec{m}$). We break this down based on the number of ways to choose each of the regions $m_1,\dots,m_6$ in \Cref{venn}. Note that no two regions overlap, the total number of non-planted nodes is $n-k$, and the total number of planted nodes is $k$. The counts then are as follows:
\begin{align*}
    \truenum(m_1)&=\binom{n-k}{m_1}\\
    \truenum(m_2)&=\binom{k}{m_2}\\
    \truenum(m_3)&=\binom{n-k-m_1}{m_3}\\
    \truenum(m_4)&=\binom{k-m_2}{m_4}\\
    \truenum(m_5)&=\binom{n-k-m_1-m_3}{m_5}\\
    \truenum(m_6)&=\binom{k-m_2-m_4}{m_6}\\
    \truenum(\vec{\ell})&=\prod_{i=1}^6\truenum(m_i).
\end{align*}

We can now fully write our expression for the variance using these abbreviations. Note that to be non-independent, $S_1$ and $S_2$ must share at least one random (non-planted) edge. This happens when $m_5\geq2$ or $m_5,m_6\geq1$, or equivalently when $\ell_0\geq2$, $\ell_0-\ell_3\geq1$. Our full expression for the variance is then as follows:

\begin{align*}
    \Var_\PP(f)&\leq\Ex_\PP\left[\sum_{S_1,S_2\text{ not independent}}I(S_1)I(S_2)\right]\\
                &=\sum_{S_1,S_2\text{ not independent}}\Ex_\PP\left[I(S_1)I(S_2)\right]\\
                &=\sum_{\ell_0=2}^{k '}\sum_{\ell_1=0}^{k '-\ell_0}\sum_{\ell_2=0}^{k '-\ell_0}
                \sum_{\ell_3=0}^{\ell_0-1}\truenum(\vec \ell)\Pr(\vec{\ell}).
\end{align*}

As in the null case, we want to find the maximum of $\truenum\cdot\Pr$ over the values of $\vec{\ell}\in\{2,\dots,k'\}\times\{0,\dots,k'-\ell_0\}\times\{0,\dots,k'-\ell_0\}\times\{0,\dots,\ell_0-1\}$ and multiply that by the total number of terms in the sum over $\ell_0,\dots,\ell_3$.

The values of $\truenum$ are asymmetric and complicated, so we will next upper-bound the variance by relaxing them. We choose to relax by counting the number of nodes in a configuration without bothering to decrease the size of the pools we choose from with each successive choice of the nodes in $m_1$, $m_2$, etc. We also enlarge the pool of non-planted nodes from $n-k$ to $n$.
Specifically, we relax to
\begin{align*}
    \num(m_1)&=\binom{n}{m_1}\\
    \num(m_2)&=\binom{k}{m_2}\\
    \num(m_3)&=\binom{n}{m_3}\\
    \num(m_4)&=\binom{k}{m_4}\\
    \num(m_5)&=\binom{n}{m_5}\\
    \num(m_6)&=\binom{k}{m_6}\\
    \num(\vec{\ell})&=\prod_{i=1}^6\num(m_i).
\end{align*}

These are all upper bounds on the corresponding $\truenum$ values. The only terms in $\Pr$ that depend on $\ell_1$ and $\ell_2$ are $\left(\frac{1}{2}\right)^{-\binom{m_2+m_6}{2}}$ and $\left(\frac{1}{2}\right)^{-\binom{m_4+m_6}{2}}$ respectively. Similarly, in the configuration counts, they are $\num(m_1)$, $\num(m_2)$ and $\num(m_3)$, $\num(m_4)$ respectively. Notably, this means that when we relax from $\truenum$ to $\num$, the portion of $\num\cdot\Pr$ that depends on $\ell_1$ does not depend on $\ell_2$ and vice versa. Therefore, when choosing $\ell_1$ and $\ell_2$ to maximize $\num\cdot\Pr$ (for any fixed $\ell_0,\ell_3$), this decouples into two separate optimization problems over $\ell_1$ and $\ell_2$ respectively. By symmetry we can set $\ell_1=\ell_2$ without loss of optimality in $\num\cdot\Pr$.

We want to find the value of $\ell_1$ that maximizes $\num(\vec \ell)\cdot\Pr(\vec\ell)$ for any fixed values of $\ell_0$ and $\ell_3$. As above, the only terms we need to consider are $\left(\frac{1}{2}\right)^{-\binom{m_2+m_6}{2}}=2^{\binom{\ell_1+\ell_3}{2}}$ from $\Pr$, as well as $\num(m_1)=\binom{n}{k '-\ell_0-\ell_1}$ and $\num(m_2)=\binom{k}{\ell_1}$ from $\num$. (Note that since $\ell_1=\ell_2$, the square of this is what shows up in $\num\cdot\Pr$. However, since it will always be positive, maximizing the square root also maximizes the square.) We call their product
\begin{align*}
    g(\ell_1)&=\num(m_1)\cdot\num(m_2)\cdot2^{\binom{\ell_1+\ell_3}{2}}\\
             &=\binom{n}{k '-\ell_0-\ell_1}\binom{k}{\ell_1}2^{\binom{\ell_1+\ell_3}{2}}.
\end{align*}

\begin{lemma}[Conditions on $\ell_0,\ell_3$ that allow us to find $\ell_1$ maximizing $g(\ell_1)$]
\label{ell-1-optimization}
    Fix values of $\ell_0$ and $\ell_3$ such that
    \begin{itemize}
        \item $\ell_3\geq 1.5\log_2(n)$, or
        \item $\ell_0\leq 2\log_2(n)$.
    \end{itemize}
    Then $g(\ell_1)$ is maximized over $\ell_1\in\{0,\dots,k'-\ell_0\}$ at $\ell_1=k'-\ell_0$.
\end{lemma}

\begin{proof}

Consider the ratio
\[h(\ell_1)=\frac{g(\ell_1+1)}{g(\ell_1)}=2^{\ell_1+\ell_3}\cdot\frac{k '-\ell_0-\ell_1}{n+\ell_0+\ell_1+1-k '}\cdot\frac{k-\ell_1}{1+\ell_1}.\]

First note that when $\ell_3\geq 1.5\log_2(n)$, $h(\ell_1)\geq 1$ for all $\ell_1$ we are considering, so the optimal value of $\ell_1$ is $k '-\ell_0$. For the remainder, we assume $\ell_0\leq 2\log_2(n)$.

Consider the ratio of ratios
\[\frac{h(\ell_1+1)}{h(\ell_1)}=2\cdot\frac{k '-\ell_0-\ell_1-1}{k '-\ell_0-\ell_1}\cdot\frac{k-\ell_1-1}{k-\ell_1}\cdot\frac{n+\ell_0+\ell_1+1-k '}{n+\ell_0+\ell_1+2-k '}\cdot\frac{\ell_1+1}{\ell_1+2}.\]
As when we used \Cref{log-convexity} in the null case, we have four fractions of the form $\frac{x}{x+1}$, so the ratio is $\geq1$ as long as each $x$ value is $\geq6$. The first is $\geq6$ except when $k '-\ell_0-7<\ell_1$. The middle two are always $\geq6$ since $\ell_1\leq k '-\ell_0\ll n$ and $n\geq k\geq (k')^2$. The fourth is $\geq 6$ except when $\ell_1<5$.

By \Cref{log-convexity}, $g(\ell_1)$ is maximized on the discrete interval $\{5,\ldots,k '-\ell_0-7\}$ at one of the endpoints. Since $\ell_0\leq 2\log_2(n)$, we have $h(\ell_1)\geq1$ for $\ell_1\geq k ' -\ell_0 - 7$, so $g(\ell_1)$ is maximized on $\{5, \ldots, k '-\ell_0\}$ at one of the endpoints. But note that for $\ell_1\leq 5$ and $\ell_0\leq2\log_2(n)$, the first fraction in the ratio will be an $\frac{x}{x+1}$ expression with $x>\log_2(n)$, so for $n\geq 2^{10}$ the first fraction will be $\geq\sqrt[3]{\frac{3}{4}}$. The same holds for the middle two fractions, so for $\ell_1\geq 1$, the ratio of ratios will be $\geq2\cdot\left(\sqrt[3]{\frac{3}{4}}\right)^3\cdot\frac{2}{3}\geq1$. Then $g(\ell_1)$ is maximized on $\{1,\ldots,k'-\ell_0\}$ at an endpoint, so we only need to consider the values of $g(\ell_1)$ at $0$, $1$, and $k '-\ell_0$.

First we compare just $0$ and $k'-\ell_0$, assuming that $\ell_0\leq 2\log_2(n)$. Note that $\frac{k '-\ell_0-\ell_1}{n+\ell_0+\ell_1+1-k '}\geq\frac{1}{n}$ and $\frac{k-\ell_1}{1+\ell_1}\geq2$, so $h(\ell_1)\geq\frac{2^{\ell_1+\ell_{3}+1}}{n}$. Then we have
\begin{align*}
    \frac{g(k'-\ell_0)}{g(0)}&=\prod_{\ell_1=0}^{k'-\ell_0-1}h(\ell_1)\\
    &\geq2^{\left(\sum_{\ell_1=0}^{k'-\ell_0-1}(\ell_1+\ell_3+1)\right)}\cdot\left(\frac1n\right)^{k'-\ell_0}\\
    \intertext{and so}
    \log_2\left(\frac{g(k'-\ell_0)}{g(0)}\right)&\geq\sum_{\ell_1=0}^{k'-\ell_0-1}\left(\ell_1+\ell_3+1\right)-(k'-\ell_0)\log_2(n)\\
    &=(k'-\ell_0)\left(\frac{k'-\ell_0-1}{2}+\ell_3+1-\log_2(n)\right)\\
    &=(k'-\ell_0)\left(\frac{4\lceil\log_2(n)\rceil-\ell_0+1}{2}+\ell_3-\log_2(n)\right)\\
    &\geq(k'-\ell_0)\left(\frac{4\log_2(n)-\ell_0+1}{2}+\ell_3-\log_2(n)\right)\\
    &=(k'-\ell_0)\left(\frac{2\log_2(n)-\ell_0+1}{2}+\ell_3\right)\\
    &\geq0.
\end{align*} This shows that $g(k'-\ell_0)>g(0)$, but we must still compare $g(k'-\ell_0)$ with $g(1)$. Here, we have
\begin{align*}
    \frac{g(k'-\ell_0)}{g(1)}&=\prod_{\ell_1=1}^{k'-\ell_0-1}h(\ell_1)\\
    &\geq2^{\left(\sum_{\ell_1=1}^{k'-\ell_0-1}(\ell_1+\ell_3)\right)}\cdot\left(\frac1n\right)^{k'-\ell_0-1},\\
    \log_2\left(\frac{g(k'-\ell_0)}{g(1)}\right)&\geq\sum_{\ell_1=1}^{k'-\ell_0-1}\left(\ell_1+\ell_3\right)-(k'-\ell_0-1)\log_2(n)\\
    &=(k'-\ell_0-1)\left(\frac{k'-\ell_0}{2}+\ell_3-\log_2(n)\right)\\
    &=(k'-\ell_0-1)\left(\frac{4\lceil\log_2(n)\rceil-\ell_0}{2}+\ell_3-\log_2(n)\right)\\
    &\geq(k'-\ell_0-1)\left(\frac{4\log_2(n)-\ell_0}{2}+\ell_3-\log_2(n)\right)\\
    &=(k'-\ell_0-1)\left(\frac{2\log_2(n)-\ell_0}{2}+\ell_3\right)\\
    &\geq0.
\end{align*} Therefore $g$ is maximized at $k'-\ell_0$, as desired.
\end{proof}

We now want to find what value of $\ell_3$ maximizes $\num\cdot\Pr$ for fixed values of $\ell_0$ and $\ell_1$. Note that we are considering values of $\ell_3\in J=\{0,\dots,\ell_0-1\}$. The terms we need to consider are now $\binom{n}{\ell_0-\ell_3}$, $\binom{k}{\ell_3}$, and $2^{2\binom{\ell_1+\ell_3}{2}-\binom{\ell_3}{2}}$. We want to find the value of $\ell_3$ that maximizes \[g(\ell_3)=\binom{n}{\ell_0-\ell_3}\cdot\binom{k}{\ell_3}\cdot2^{2\binom{\ell_1+\ell_3}{2}-\binom{\ell_3}{2}}.\]

\begin{lemma}[Conditions on $\ell_0$, $\ell_1$ that allow us to find $\ell_3$ maximizing $g(\ell_3)$]
\label{ell-3-optimization}

    Fix values of $\ell_0$ and $\ell_1$ such that
    \begin{itemize}
        \item $\ell_1\geq \log_2(n)$, or
        \item $\ell_0\geq 2\log_2(n)$.
    \end{itemize}
    Then $g(\ell_3)$ is maximized over $\ell_3\in\{0,\dots,\ell_0-1\}$ at $\ell_3=\ell_0-1$.

\end{lemma}

\begin{proof}

We again consider the ratio
\[h(\ell_3)=\frac{g(\ell_3+1)}{g(\ell_3)}=2^{2\ell_1+\ell_3}\cdot\frac{k-\ell_3}{1+\ell_3}\cdot\frac{\ell_0-\ell_3}{n-\ell_0+\ell_3+1}.\]
Note that we can lower bound the ratios since $\frac{\ell_0-\ell_3}{n-\ell_0+\ell_3+1}\geq\frac{1}{n}$ and $\frac{k-\ell_3}{1+\ell_3}\geq 2$, which gives us $h(\ell_3)\geq\frac{2^{2\ell_1+\ell_3+1}}{n}$. Then for $\ell_1\geq\log_2(n)$, $h(\ell_3)\geq 1$ for all $\ell_3\in J\setminus\{\ell_0-1\}$, so when $\ell_1\geq\log_2(n)$, $g(\ell_3)$ is maximized at $\ell_3=\ell_0-1$. For the remainder, we assume $\ell_0 \ge 2 \log_2(n)$.

Again consider the ratio of ratios
\[\frac{h(\ell_3+1)}{h(\ell_3)}=2\cdot\frac{\ell_0-\ell_3-1}{\ell_0-\ell_3}\cdot\frac{k-\ell_3-1}{k-\ell_3}\cdot\frac{n-\ell_0+\ell_3+1}{n-\ell_0+\ell_3+2}\cdot\frac{\ell_3+1}{\ell_3+2}.\]

As when we used \Cref{log-convexity} in the null case and for $\ell_1$, we have four fractions of the form $\frac{x}{x+1}$, so the ratio is $\geq1$ as long as each $x$ value is $\geq6$. The first term is $\geq6$ except when $\ell_0-7<\ell_3$. The middle two terms are always $\geq6$ since $\ell_3\leq \ell_0-1\ll n$ and $n\geq k\geq (k')^2$. The fourth term is $\geq 6$ except when $\ell_3<5$.

By \Cref{log-convexity}, $g(\ell_3)$ is maximized on the discrete interval $\{5,\ldots,\ell_0-7\}$ at one of the endpoints. Since $\ell_0\geq 2\log_2(n)$, we have $h(\ell_3)\geq1$ for $\ell_3\geq \ell_0 - 7$, so $g(\ell_3)$ is maximized on $\{5,\dots, \ell_0-1\}$ at one of the endpoints.

But note that for $\ell_3\leq 5$ and $\ell_0\geq2\log_2(n)$, the first fraction in the ratio will be an $\frac{x}{x+1}$ expression with $x>\log_2(n)$, so for $n\geq 2^{10}$, the first fraction will be $\geq\sqrt[3]{\frac{3}{4}}$. The same holds for the middle two fractions, so for $\ell_3\geq 1$, the ratio of ratios will be $\geq2\cdot\left(\sqrt[3]{\frac{3}{4}}\right)^3\cdot\frac{2}{3}\geq1$. Then $g(\ell_3)$ is maximized on $\{1,\dots,\ell_0-1\}$ at an endpoint, so we only need to consider the values of $g(\ell_3)$ at $0$, $1$, and $\ell_0-1$.

First we compare just $0$ and $\ell_0-1$, assuming that $\ell_0\geq 2\log_2(n)$. Then, recalling $h(\ell_3)\geq\frac{2^{2\ell_1+\ell_3+1}}{n}$, we have
\begin{align*}
    \frac{g(\ell_0-1)}{g(0)}&=\prod_{\ell_3=0}^{\ell_0-2}h(\ell_3)\\
    &\geq2^{\left(\sum_{\ell_3=0}^{\ell_0-2}(2\ell_1+\ell_3+1)\right)}\cdot\left(\frac1n\right)^{\ell_0-1}
    \intertext{and so}
    \log_2\left(\frac{g(\ell_0-1)}{g(0)}\right)&\geq\sum_{\ell_3=0}^{\ell_0-2}\left(2\ell_1+\ell_3+1\right)-(\ell_0-1)\log_2(n)\\
    &=(\ell_0-1)\left(\frac{\ell_0-2}{2}+2\ell_1+1-\log_2(n)\right)\\
    &\geq(\ell_0-1)\left(\frac{2\log_2(n)-2}{2}+2\ell_1+1-\log_2(n)\right)\\
    &=(\ell_0-1)\left(2\ell_1\right)\\
    &\geq0.
\end{align*} This directly shows that $g(\ell_0-1)>g(0)$, but we must still compare $g(\ell_0-1)$ with $g(1)$. Here, we have

\begin{align*}
    \frac{g(\ell_0-1)}{g(1)}&=\prod_{\ell_3=1}^{\ell_0-2}h(\ell_3)\\
    &\geq2^{\left(\sum_{\ell_3=1}^{\ell_0-2}(2\ell_1+\ell_3+1)\right)}\cdot\left(\frac1n\right)^{\ell_0-2}
    \intertext{and so}
    \log_2\left(\frac{g(\ell_0-1)}{g(1)}\right)&\geq\sum_{\ell_3=1}^{\ell_0-2}\left(2\ell_1+\ell_3+1\right)-(\ell_0-2)\log_2(n)\\
    &=(\ell_0-2)\left(\frac{\ell_0-1}{2}+2\ell_1+1-\log_2(n)\right)\\
    &\geq(\ell_0-2)\left(\frac{2\log_2(n)-1}{2}+2\ell_1+1-\log_2(n)\right)\\
    &=(\ell_0-2)\left(2\ell_1+\frac{1}{2}\right)\\
    &\geq0.
\end{align*} Therefore $g$ is maximized at $\ell_0-1$, as desired.
\end{proof}

\begin{lemma}[An unconditional maximum for $\num\cdot\Pr$]\label{ell-0-optimization}
    For all $\vec\ell$ satisfying $2\leq\ell_0\leq k'$, $0\leq\ell_1\leq k'-\ell_0$, $0\leq\ell_2\leq k'-\ell_0$, $0\leq\ell_3\leq\ell_0-1$, we have $\num(\vec \ell)\cdot\Pr(\vec\ell)\leq\num(\vec \ell^*)\cdot\Pr(\vec\ell^*)$, where \[\vec\ell^*=\begin{pmatrix}
    2\\k'-2\\k'-2\\1
\end{pmatrix}.\]
\end{lemma}

\begin{proof}
For any given value of $\ell_0$, we must have either $\ell_0>2\log_2(n)$ or $\ell_0\leq2\log_2(n)$. In the former case, the second condition of \Cref{ell-3-optimization} gives us that $\num\cdot\Pr$ is maximized at $\ell_3=\ell_0-1$ regardless of the value of $\ell_1$. But then we satisfy the first condition of \Cref{ell-1-optimization}, so $\num\cdot\Pr$ is maximized at both $\ell_3=\ell_0-1$ and $\ell_1=k '-\ell_0$. In the latter case, the second condition of \Cref{ell-1-optimization} gives us that $\num\cdot\Pr$ is maximized at $\ell_1=k '-\ell_0$. But then we satisfy the first condition of \Cref{ell-3-optimization}, so $\num\cdot\Pr$ is maximized at both $\ell_1=k '-\ell_0$ and $\ell_3=\ell_0-1$. (And again we can assume $\ell_2=\ell_1$ without loss of maximality, by symmetry.)

Now for any value of $\ell_0$, $\num\cdot\Pr$ is maximized at $\ell_1=k '-\ell_0$ and $\ell_3=\ell_0-1$. We will update $\num$ and $\Pr$ by plugging in these values, giving us a single-variable optimization problem for $\ell_0$. Updating $\num$ gives us

\begin{align*}
    \num(m_1)&=\binom{n}{0}\\
    \num(m_2)&=\binom{k}{k'-\ell_0}\\
    \num(m_3)&=\binom{n}{0}\\
    \num(m_4)&=\binom{k}{k'-\ell_0}\\
    \num(m_5)&=\binom{n}{1}\\
    \num(m_6)&=\binom{k}{\ell_0-1}\\
    \num(\vec{\ell})&=\prod_{i=1}^6\num(m_i)\\
    &=n\binom{k}{k'-\ell_0}^2\binom{k}{\ell_0-1}.
\end{align*}

Similarly, updating $\Pr$ gives us
\begin{align*}
    \Pr(\vec{\ell})&=\left(\frac{1}{2}\right)^{2\binom{k '}{2}-2\binom{k'-1}{2}-\binom{\ell_0}{2}+\binom{\ell_0-1}{2}}\\
    &=\left(\frac{1}{2}\right)^{2(k'-1)-(\ell_0-1)}\\
    &=\left(\frac{1}{2}\right)^{2k'-\ell_0-1}.
\end{align*}

Now our goal is simply to maximize $\num\cdot\Pr=n\binom{k}{k'-\ell_0}^2\binom{k}{\ell_0-1}\cdot2^{-2k'+\ell_0+1}=:g(\ell_0)$ over $\ell_0\in J=\{2,\dots,k'\}$. We again consider the ratio
\begin{align*}
    \frac{g(\ell_0+1)}{g(\ell_0)}&=2\left(\frac{k'-\ell_0}{k-k'+\ell_0+1}\right)^2\left(\frac{1+k-\ell_0}{\ell_0}\right)\\
    &\leq\frac{k(k'-2)^2}{(k-k'+3)^2}\\
    &\leq\left(\frac{k'-2}{k'-1}\right)^2<1.
\end{align*}
Then for $k\geq (k')^2$, $g(\ell_0)$ is decreasing for $\ell_0\in J$, so $\num\cdot\Pr$ is maximized at $\ell_0=2$. This gives us the desired value of $\vec\ell^*$.
\end{proof}

\begin{proof}[Proof of \Cref{planted-variance}]
We have
\begin{align*}
    \Vop_\PP(f)&\leq\sum_{\ell_0=2}^{k '}\sum_{\ell_1=0}^{k '-\ell_0}\sum_{\ell_2=0}^{k '-\ell_0}\sum_{\ell_3=0}^{\ell_0-1}\num(\vec \ell)\Pr(\vec{\ell})\\
    &\leq\sum_{\ell_0=2}^{k '}\sum_{\ell_1=0}^{k '-\ell_0}\sum_{\ell_2=0}^{k '-\ell_0}\sum_{\ell_3=0}^{\ell_0-1}\num(\vec \ell^*)\Pr(\vec\ell^*)\\
    &\leq(k')^4\num(\vec \ell^*)\Pr(\vec\ell^*)\\
    &=(k')^4nk\binom{k}{k'-2}^2 2^{-2k'+3}\\
    &\leq\binom{k}{k'}^2 (k')^4nk2^{-2k'+3}\\
    &\leq\binom{k}{k'}^2 (k')^4nk2^{-8\log_2(n)+3}\\
    &=\binom{k}{k'}^2\frac{8(k')^4nk}{n^8}\\
    &=\binom{k}{k'}^2\frac{8(k')^4k}{n^7}\\
    &\leq\binom{k}{k'}^2\frac{1}{n^2}
    \intertext{and so}
    \sqrt{\Var_\PP(f)}&\leq\frac{1}{n}\binom{k}{k'}.
\end{align*}

From~\eqref{diff-exp}, the difference of expectations is $\geq\frac{1}{2}\binom{k}{k'}$, and the square root of the variance under planted is $\leq\binom{k}{k'}\frac{1}{n}$, so since $\frac{1}{n}\binom{k}{k'}=o\left(\frac{1}{2}\binom{k}{k'}\right)$, the variance of the planted distribution satisfies the desired separability condition as well, finishing the proof of \Cref{planted-variance}.
\end{proof}

Now \Cref{main-result} follows as an immediate consequence of \Cref{null-variance} and \Cref{planted-variance}.

\section{Proofs for Spectral Methods}

\subsection{General Theorem for Spectral Methods}

The polynomial that achieves strong separation will take the form $\Tr[\tau(M)] = \sum_i \tau(\lambda_i)$ for a certain univariate polynomial $\tau$, where $\lambda_1 \ge \lambda_2 \ge \cdots$ are the eigenvalues of $M$. The polynomial $\tau$, constructed below, outputs values close to 0 on the interval $[-\Delta_0,\Delta_0]$ and outputs values close to 1 on the interval $[1-\Delta_1,1+\Delta_1]$.

\begin{proposition}[Polynomial for spectral methods]\label{spectral-poly-result}

For any integers $k\ge k'\geq1$, and any $\Delta_0,\Delta_1\in(0,1)$ such that $\Delta_0+\Delta_1\leq 1$, there is a degree-$(k+k'+1)$ polynomial $\tau=\tau_{k,k'}:\RR\to\RR$ such that \[|\tau(y)|\leq(k+k'+1)\left(\frac{4ek}{k'}\right)^{k'}\Delta_0^{k+1}\] whenever $|y|\leq\Delta_0$ and \[|1-\tau(y)|\leq (k+k'+1)\left(\frac{2ek\Delta_1}{k'}\right)^{k'}\Delta_1e^{k\Delta_1}\] whenever $|1-y|\leq\Delta_1$.

\end{proposition}

One candidate polynomial that immediately comes to mind is $\tau(y) = y^{p}$, since it works very well around $0$ and will equal $1$ at $1$. However, it diverges at any constant $1+\epsilon$ as $n$ goes to $\infty$ since the polynomial degree increases with $n$. We can modify this to $\tau(y)=y^{p_1}(1-y)^{p_2}$. This no longer diverges in either $(-\epsilon,\epsilon)$ or $(1-\epsilon,1+\epsilon)$ for properly chosen $p_1$ and $p_2$, but it converges to $0$ in both instead of converging to $1$ near $1$ as desired. An astute reader will notice that this is exactly the behavior we want for the \textit{derivative} of our polynomial, and integrating this will in fact produce all of our desired properties. We learned via AI that there is also a probabilistic interpretation of the threshold polynomial we construct here: for $y \in [0,1]$, $\tau_{k,k'}(y)$ is the probability that a Binomial$(k+k'+1,y)$ random variable strictly exceeds $k$; see \Cref{rem:binomial-threshold}. As a result, there is an alternative slick proof of the threshold behavior on $[0,1]$ via Hoeffding's inequality.

\begin{proof}
    Define $\tau(y)=C\int_0^yt^k(1-t)^{k'}\,dt$ for some $C>0$ to be chosen later. This construction generalizes that of~\cite[Proposition~4.1]{SW-estimation}, and the intuition is that the \emph{derivative} of $\tau$ should have a high-order zero at both $0$ and $1$ to make the function ``flat'' near those points.

    Clearly, $\tau(0)=0$. By the definition of the Euler beta function, denoted $B$, we have
    \begin{align*}
        \tau(1)&=C\int_0^1t^k(1-t)^{k'}\,dt\\
        &=C\cdot B(k+1,k'+1)\\
        &=C\frac{\Gamma(k+1)\Gamma(k'+1)}{\Gamma(k+k'+2)}\\
        &=C\frac{(k!)(k'!)}{(k+k'+1)!}\\
        &=\frac{C}{k+k'+1}\binom{k+k'}{k}^{-1}.
    \end{align*}
    Choosing $C=(k+k'+1)\binom{k+k'}{k}$, we get $\tau(1)=1$.

    For $|y| \le \Delta_0$, we have \begin{align*}
        |\tau(y)|&=|\tau(y)-\tau(0)|\\
        &=|C\int_0^y t^k(1-t)^{k'}\,dt|\\
        &\leq C\cdot\Delta_0\cdot\Delta_0^k(1+\Delta_0)^{k'}\\
        &=(k+k'+1)\binom{k+k'}{k}\Delta_0^{k+1}(1+\Delta_0)^{k'}\\
        &\leq(k+k'+1)\left(\frac{(k+k')e}{k'}\right)^{k'}\Delta_0^{k+1}(1+\Delta_0)^{k'}\\
        &=(k+k'+1)\left(\frac{(k+k')e(1+\Delta_0)}{k'}\right)^{k'}\Delta_0^{k+1}\\
        &\leq(k+k'+1)\left(\frac{4ek}{k'}\right)^{k'}\Delta_0^{k+1}
    \end{align*} as desired.

For $|1-y| \le \Delta_1$, we have \begin{align*}
        |\tau(1)-\tau(y)|&=|1-\tau(y)|\\
        &=|1-C\int_0^y t^k(1-t)^{k'}\,dt|\\
        &=|C\int_y^1 t^k(1-t)^{k'}\,dt|\\
        &=|C\int_0^{1-y}(t')^{k'}(1-t')^k\,dt'| \qquad \text{where } t' = 1-t\\
        &\leq C\cdot\Delta_1\cdot\Delta_1^{k'}(1+\Delta_1)^k\\
        &=(k+k'+1)\binom{k+k'}{k}\Delta_1^{k'+1}(1+\Delta_1)^{k}\\
        &\leq(k+k'+1)\left(\frac{(k+k')e}{k'}\right)^{k'}\Delta_1^{k'+1}(1+\Delta_1)^{k}\\
        &=(k+k'+1)\left(\frac{(k+k')e\Delta_1}{k'}\right)^{k'}\Delta_1(1+\Delta_1)^{k}\\
        &\leq(k+k'+1)\left(\frac{2ek\Delta_1}{k'}\right)^{k'}\Delta_1e^{k\Delta_1}
    \end{align*} as desired.
\end{proof}

\begin{lemma}\label{spectral-thm-poly}
    Under the conditions of \Cref{spectral-main-thm}, strong separation (\Cref{strong-sep}) of $\PP$ and $\QQ$ is achieved by the polynomial
    \[f(Y)=\Tr[\tau_{k,k'}(M(Y))]=\sum_{i=1}^m\tau_{k,k'}(\lambda_i),\]
    provided that the parameters satisfy the following further conditions:
    \begin{itemize}
        \item $k=\lceil b\log m\rceil$,
        \item $k'=\lfloor cb\log m\rfloor$,
        \item $b=\frac{3}{1-\Delta_0}$,
        \item $c=\frac{1-\Delta_0}{6\log\left(\frac{24e}{1-\Delta_0}\right)}$.
        \item Note $c < 1$ for all $\Delta_0 \in (0,1)$, so that $k > k'$.
    \end{itemize}
\end{lemma}

\begin{lemma}\label{spectral-poly-near-zero}
    Under the conditions of \Cref{spectral-main-thm}, using the polynomial and parameters chosen in \Cref{spectral-thm-poly}, we have $\Pr_{Y \sim \QQ}\left(|f(Y)|\leq \frac{1}{m}\right)\geq P$.
\end{lemma}

\begin{proof}
    With probability $\ge P$, we have that $\lambda_i = \lambda_i(M)\in[-\Delta_0,\Delta_0]$ for $1\leq i\leq m$, and therefore
    \begin{align*}
        |f(Y)|&=\left|\sum_{i=1}^m\tau_{k,k'}(\lambda_i)\right|\\
        &\leq\sum_{i=1}^m|\tau_{k,k'}(\lambda_i)|\\
        &\leq\sum_{i=1}^m\left|(k+k'+1)\left(\frac{4ek}{k'}\right)^{k'}\Delta_0^{k+1}\right|\\
        &\leq m\left|(k+k'+1)\left(\frac{4ek}{k'}\right)^{k'}\Delta_0^{k}\right|\\
        &\leq\exp[\log m+\log(2k)+k'\log(4e(2/c))+k\log(\Delta_0)]\quad\text{for large enough $m$}\\
        &\leq\exp[\log m+\log(2b\log m+2)+bc\log(4e(2/c))\log m-k(1-\Delta_0)]\\
        &\leq\exp[\log m+\log(2b\log m+2)+bc(\log(4e/c)+\log 2)\log m-(b\log m)(1-\Delta_0)]\\
        &\overset{(a)}{\leq}\exp[\log m+\log(2b\log m+2)+bc\frac{1.8e}{e+1}\log(4e/c)\log m-(b\log m)(1-\Delta_0)]\\
        &\leq\exp[(\log m)(1+\frac{2e}{e+1}bc\log(4e/c)-b(1-\Delta_0))] \quad \text{for large enough $m$} \\
        &\overset{(b)}{\leq}\exp[(\log m)(1+1-3)]\\
        &\leq\frac{1}{m},
    \end{align*}
    where whenever we assume large enough $m$, we also use that $b$ and $c$ are constant. We used in step~(a) that $\log(4e/c)+\log(2)<\frac{1.8e}{e+1}\log(4e/c)$ holds numerically for all $c\in(0,1.2]$, and that we have $c\in(0,1)$. We used in step~(b) above that the definitions of $b$ and $c$ give us that $b=\frac{3}{1-\Delta_0}\implies -b(1-\Delta_0)=-3$ and $c=\frac{1-\Delta_0}{6\log\left(\frac{24e}{1-\Delta_0}\right)}\implies \frac{2e}{e+1}bc\log(4e/c)\leq 1$. To see the latter claim, first insert the values of $b$ and $c$, which gives us \begin{align*}
        2\frac{e}{e+1}bc\log(4e/c)&=2\frac{e}{e+1}\frac{3}{1-\Delta_0}\frac{1-\Delta_0}{6\log\left(\frac{24e}{1-\Delta_0}\right)}\log(4e/c)\\
        &=\frac{e}{e+1}\frac{\log\left(\frac{4e\cdot6\log\left(\frac{24e}{1-\Delta_0}\right)}{(1-\Delta_0)}\right)}{\log\left(\frac{24e}{1-\Delta_0}\right)}\\
        &=\frac{e}{e+1}\frac{\log\log\left(\frac{24e}{1-\Delta_0}\right)+\log\left(\frac{24e}{1-\Delta_0}\right)}{\log\left(\frac{24e}{1-\Delta_0}\right)}\\
        &\leq1\quad\text{as long as }\frac{24e}{1-\Delta_0}>1,
    \end{align*} which holds for any $\Delta_0\in(0,1)$.
\end{proof}

\begin{lemma}\label{spectral-poly-near-one}
    Under the conditions of \Cref{spectral-main-thm}, using the polynomial and parameters chosen in \Cref{spectral-thm-poly}, we have $\Pr_{Y \sim \PP}\left(|f(Y)-1|\leq \frac{1}{m}\right)\geq P$.
\end{lemma}

\begin{proof}
    With probability $\ge P$, we have that $\lambda_1\in[1-\Delta_1,1+\Delta_1]$ and $\lambda_i(M)\in[-\Delta_0,\Delta_0]$ for $2\leq i\leq m$, and therefore \begin{align*}
        |f(Y)-1|&=\left|-1+\sum_{i=1}^m\tau_{k,k'}(\lambda_i)\right|\\
        &=\left|\left(\tau_{k,k'}(\lambda_1)-1\right)+\sum_{i=2}^m\tau_{k,k'}(\lambda_i)\right|\\
        &\le|1-\tau_{k,k'}(\lambda_1)|+\sum_{i=2}^m|\tau_{k,k'}(\lambda_i)|.
    \end{align*}
    As the proof of \Cref{spectral-poly-near-zero} shows, $|\tau_{k,k'}(\lambda_i)|\leq\frac{1}{m^2}$, so this second term is upper bounded by $\frac{m-1}{m^2}$. The first term is bounded by \Cref{spectral-poly-result}, which gives us that \begin{align*}
        |1-\tau_{k,k'}(\lambda_1)|&\leq(k+k'+1)\left(\frac{2ek\Delta_1}{k'}\right)^{k'}\Delta_1e^{k\Delta_1}\\
        &\leq\exp[\log(2k)+k'\log(4e/c)+k'\log(\Delta_1)+k\Delta_1]\quad\text{for large enough $m$}\\
        &\leq\exp[\log(3b\log m)+bc\log(4e/c)\log(m)+k'\log(\Delta_1)+\Delta_1\left(\frac{3}{1-\Delta_0}\log m+1\right)]\\
        &\overset{(a)}{\leq}\exp[\log m+k'\log(\Delta_1)]\quad\text{for large enough $m$}\\
        &\overset{(b)}{\leq}\exp[-2\log m]\quad\text{for large enough $m$},
    \end{align*}
    where (a) follows from the fact that $bc\log(4e/c)\leq\frac{e+1}{2e}$, which we showed in the proof of \Cref{spectral-poly-near-zero}, and that $\Delta_1\frac{3}{1-\Delta_0}<\frac{3(1-\Delta_0)^{5}}{(24e)^6}<\frac{1}{(24e)^5}\ll\frac{e-1}{2e}$, and (b) follows from our condition of $\Delta_1<\left(\frac{1-\Delta_0}{24e}\right)^6\implies k'\log(\Delta_1)\leq bc\log(m)\log(\Delta_1)-\log(\Delta_1)<\frac{6\log\left(\frac{1-\Delta_0}{24e}\right)}{2\log\left(\frac{24e}{1-\Delta_0}\right)}\log m=-3\log m$, where the strict inequality holds for $m$ large enough. Then as desired, $|f(Y)-1|\leq\frac{1}{m^2}+\frac{m-1}{m^2}=\frac{1}{m}$.
\end{proof}

\begin{theorem}[Hypercontractivity]\label{basic-hypercontractivity}
    Let $\nu\in(0,1/2]$, let $h:\RR^m\to\RR$ be a polynomial, and let $x=(x_1,\dots,x_m)$ be independent random variables each distributed as $\mathcal{N}(0,1)$ or $\operatorname{Ber}(p_i)$ with $\min(p_i,1-p_i) \ge \nu$.
    We then have that \[\Ex[h(x)^4]\leq(9/\nu)^{\deg(h)}\Ex[h(x)^2]^2.\]

    See Theorem~10.21 of~\cite{boolean-book} for the proof for discrete random variables. The extension to Gaussian random variables is obtained by approximating a Gaussian by the sum of Bernoullis as in the proof of the Gaussian Hypercontractivity Theorem in~\cite[Section~11.1]{boolean-book}.
\end{theorem}

\begin{corollary}\label{spectral-vari-bound}
    In the setting of \Cref{spectral-main-thm}, using the polynomial and parameters chosen in \Cref{spectral-thm-poly}, the polynomial $g(X)$ defined as the composition of polynomials from the original $\{X_i\}$ to $f(Y)$ as defined by \Cref{spectral-thm-poly} satisfies
    \[\EE_{\QQ}(g(X)-0)^2\leq\frac{1}{m^2}(1-1/\sqrt2)^{-1}\leq\frac{4}{m^2}\]
    and
    \[\EE_{\PP}(g(X)-1)^2\leq\frac{1}{m^2}(1-1/\sqrt2)^{-1}\leq\frac{4}{m^2}.\]
\end{corollary}

\begin{proof}
Note that the polynomial $g(X)$ has degree $\le dD(k+k'+1)$ and the original variables are Gaussian, Rademacher, or Bernoulli as desired when we set $X=\{X_i\}$. Further, $(g(X)-y)^2\leq\frac{1}{m^2}$ with probability $\geq P$, where $y=0$ under $\QQ$ and $y=1$ under $\PP$, as shown in \Cref{spectral-poly-near-zero} and \Cref{spectral-poly-near-one} for the $\QQ$ and $\PP$ distributions respectively. We also have that
     \begin{align*}
        P&\geq1-\frac{1}{2}(\nu/9)^{\frac{8dD}{1-\Delta_0}\log m}\\
        &\geq1-\frac{1}{2}(\nu/9)^{2dDk}\\
        &\geq1-\frac{1}{2}(\nu/9)^{dD(k+k'+1)},
    \end{align*} where $\nu$ is the product measure parameter of $\PP$ or $\QQ$ as in \Cref{spectral-main-thm}, and noting that \Cref{spectral-main-thm} guarantees the first line and the choices of parameters in \Cref{spectral-thm-poly} guarantee the rest, so
    \[P\geq1-\frac{1}{2}(\nu/9)^{dD(k+k'+1)}.\]

    Then let $h(X)=g(X)-y$, which is a polynomial of degree at most $dD(k+k'+1)$ in variables which are Gaussian, Rademacher, or Bernoulli as desired. If $\EE[h^2]\leq\frac{1}{m^2}$, we are done, so assume $\EE[h^2]>\frac{1}{m^2}$. Using \Cref{basic-hypercontractivity} and the Paley--Zygmund inequality, we have \[\delta:=\Pr\left(h^2>\frac{1}{m^2}\right)\geq\left(1-\frac{1}{m^2}/\EE[h^2]\right)^2\frac{\EE[h^2]^2}{\EE[h^4]}\ge\left(1-\frac{1}{m^2}/\EE[h^2]\right)^2\left(\frac{\nu}{9}\right)^{dD(k+k'+1)}.\] Equivalently, we have \[\EE[h^2]\leq\frac{1/m^2}{1-\sqrt{\delta(9/\nu)^{dD(k+k'+1)}}}.\] Then since $\delta\leq\frac{1}{2}(\nu/9)^{dD(k+k'+1)}$ by assumption, we have $\EE[h^2]=\EE(g(X)-y)^2\leq\frac{1}{m^2}(1-1/\sqrt{2})^{-1}$ under both distributions as desired.
\end{proof}

\begin{lemma}\label{spectral-exp-diff-bound}
    In the setting of \Cref{spectral-main-thm}, using the polynomial and parameters chosen in \Cref{spectral-thm-poly}, \[\left|\Ex_{Y\sim\PP}[f(Y)]-\Ex_{Y\sim\QQ}[f(Y)]\right|>\frac{1}{2}.\]
\end{lemma}

\begin{proof}
By \Cref{spectral-vari-bound}, $\Ex_{\PP}[(g(X)-1)^2]=\Ex_{Y\sim\PP}[(f(Y)-1)^2]\leq\frac{4}{m^2}$. Then by Jensen's inequality, $(\Ex_{Y\sim\PP}[f(Y)]-1)^2\leq\frac{4}{m^2}$, so $|\Ex_{Y\sim\PP}[f(Y)]-1|\leq\frac{2}{m}$.

We also get from \Cref{spectral-vari-bound} that $\Ex_{\QQ}[(g(X))^2]=\Ex_{Y\sim\QQ}[(f(Y))^2]\leq\frac{4}{m^2}$, so by Jensen's inequality again, $(\Ex_{Y\sim\QQ}[f(Y)])^2\leq\frac{4}{m^2}$, so $|\Ex_{Y\sim\QQ}[f(Y)]|\leq\frac{2}{m}$.

Combining these, we get that \[\left|\Ex_{Y\sim\PP}[f(Y)]-\Ex_{Y\sim\QQ}[f(Y)]\right|\geq1-|\Ex_{Y\sim\PP}[f(Y)]-1|-|\Ex_{Y\sim\QQ}[f(Y)]|\geq1-\frac{4}{m}>\frac{1}{2}. \qedhere \]
\end{proof}

\begin{proof}[Proof of \Cref{spectral-thm-poly}]
 By \Cref{spectral-vari-bound}, and noting that $\Var(f(x))\leq\Ex[f(x)^2]$ by the definition of variance, we have that \[\sqrt{\max\{\Var_{\PP}[g(X)],\Var_{\QQ}[g(X)]\}}=\sqrt{\max\{\Var_{Y\sim\PP}[f(Y)],\Var_{Y\sim\QQ}[f(Y)]\}}\leq\frac{2}{m}.\]

By \Cref{spectral-exp-diff-bound}, we have that \[\frac{1}{2}<\left|\Ex_{Y\sim\PP}[f(Y)]-\Ex_{Y\sim\QQ}[f(Y)]\right|.\]

Then since clearly $\frac{2}{m}=o\left(\frac{1}{2}\right)$, $f(Y)$ strongly separates $\PP$ and $\QQ$ as defined in \Cref{strong-sep}, finishing the proof of \Cref{spectral-thm-poly}.
\end{proof}

\begin{proof}[Proof of \Cref{spectral-main-thm}]
    By \Cref{spectral-thm-poly}, the polynomial $f(Y)$ satisfies \Cref{spectral-main-thm} with $k=\lceil b\log (m)\rceil$, $k'=\lfloor bc\log(m)\rfloor$, $b=\frac{3}{1-\Delta_0}$, and $c=\frac{1-\Delta_0}{6\log\left(\frac{24e}{1-\Delta_0}\right)}$. This polynomial does in fact have degree $\deg(f(Y))\leq\frac{8D}{1-\Delta_0}\log(m)$ since $\deg(f(Y))\leq D(k+k'+1)\leq 2Dk$ and $k=\lceil\frac{3}{1-\Delta_0}\log(m)\rceil$, so $k\leq\frac{4}{1-\Delta_0}\log(m)$.
\end{proof}

\subsection{Application: Planted Clique}

Before proving this we establish a necessary bound on the spectral radius of a symmetric $n\times n$ matrix of independent identically drawn Rademacher random variables with arbitrarily placed (while still preserving symmetry) deterministic zeros.

\begin{proposition}\label{spectral-radius-bound}
    Let $A\in\{-1,0,1\}^{n\times n}$ be a symmetric $n\times n$ matrix with deterministic zeros placed arbitrarily on any set of entries $K$ so long as $(i,j)\in K\implies (j,i)\in K$, and otherwise composed of independent (up to symmetry), identically drawn Rademacher random variables.
    Then
    \[\Pr(\|A\|_{\mathrm{op}}>c\sqrt{n})<e^{-n}\]
    for a constant $c=4\sqrt{1+\log(9)+\log(2)}$.
\end{proposition}

We follow the proof sketch of Proposition 2.4 in~\cite{rv-spectral}, and use the concentration properties of Rademacher random variables to find an exact constant $c$. The epsilon net and union bound method does not give us the sharpest possible constant $c$, but it does let us prove a bound with exponentially small failure probability in $n$, which, as noted above, is what we expect to have in most applications of spectral methods.

\begin{proof}
First note that since $A$ is symmetric, $A_{ij}=A_{ji}$ and $\|A\|_{\mathrm{op}}=\max\limits_{x\in S^{n-1}}|\langle Ax,x\rangle|$. For any particular $x\in S^{n-1}$, we have that $\langle Ax,x\rangle=x^\intercal Ax=\sum\limits_{(i,j)\not\in K}A_{ij}x_ix_j=\sum\limits_{\substack{i<j\\(i,j)\notin K}}2A_{ij}x_ix_j+\sum\limits_{(i,i)\not\in K}A_{ii}x_i^2$. Thinking of this as a single-dimensional sum, we can use the concentration inequality $\Pr[\sum_k A_ky_k>t\|y\|_2]\le e^{-t^2/2}$ from~\cite{Rademacher-concentration}. We have that
\begin{align*}
    \|y\|_2&=\sqrt{\sum\limits_{\substack{i<j\\(i,j)\notin K}}(2x_ix_j)^2+\sum\limits_{(i,i)\not\in K}x_i^4}\\
    &\leq\sqrt{\sum\limits_{\substack{i<j\\(i,j)\notin K}}(2x_ix_j)^2+\sum\limits_{(i,i)\not\in K}2x_i^4}\\
    &=\sqrt{2\sum\limits_{(i,j)\not\in K}x_i^2x_j^2}\\
    &\leq\sqrt{2\sum\limits_{i,j}x_i^2x_j^2}\\
    &=\sqrt{2}\|x\|_2^2\\
    &=\sqrt{2},
\end{align*}
so we get
\[\Pr[\langle Ax,x\rangle>\sqrt{2}t]\leq\Pr[\langle Ax,x\rangle>t\|y\|_2]\leq e^{-t^2/2},\]
or
\[\Pr[\langle Ax,x\rangle>s]\leq e^{-s^2/4}.\]
By the symmetry of the bounds, applying the same logic to $-A$ yields the two-sided tail bound:
\[\Pr[|\langle Ax,x\rangle|>s]\leq 2e^{-s^2/4}.\]

Using any epsilon net $\mathcal{N}_{\eps}$ over $S^{n-1}$, we can bound the operator norm of $A$ using an approximation argument. Let $x \in S^{n-1}$ be the vector maximizing $|\langle Ax, x \rangle|$, so $\|A\|_{\mathrm{op}} = |\langle Ax, x \rangle|$. By definition of the net, there exists $y \in \mathcal{N}_\eps$ such that $\|x-y\|_2 \leq \eps$. We have:
\begin{align*}
    \|A\|_{\mathrm{op}} - |\langle Ay, y \rangle| &\leq |\langle Ax, x \rangle - \langle Ay, y \rangle| \\
    &\leq |\langle A(x-y), x \rangle| + |\langle Ay, x-y \rangle| \\
    &\leq \|A(x-y)\|_2 \|x\|_2 + \|Ay\|_2 \|x-y\|_2 \\
    &\leq \|A\|_{\mathrm{op}}\|x-y\|_2 + \|A\|_{\mathrm{op}}\|x-y\|_2 \\
    &\leq 2\eps\|A\|_{\mathrm{op}}.
\end{align*}
Rearranging yields $\|A\|_{\mathrm{op}}(1-2\eps) \leq |\langle Ay,y \rangle|$, giving us the bound over the continuous sphere:
\[\max_{x\in S^{n-1}}|\langle Ax,x\rangle|=\|A\|_{\mathrm{op}}\leq\frac{1}{1-2\eps}\max_{x\in\mathcal{N}_{\eps}}|\langle Ax,x\rangle|.\]

We can do this for any $\eps<\frac{1}{2}$, and we choose $\eps=\frac{1}{4}$ for simplicity, which lets us bound the size of the net as $|\mathcal{N}_\eps|\le 9^n$ (via standard volumetric arguments, e.g., Corollary 4.2.11 in~\cite{Vershynin-HDP}). We can now bound the operator norm using a union bound. We have
\begin{align*}
    \Pr(\|A\|_{\mathrm{op}}>2s)&\le \Pr\left(\max_{x\in\mathcal{N}_{\eps}}|\langle Ax,x\rangle|>s\right)\\
    &\le |\mathcal{N}_\eps|\max_{x\in\mathcal{N}_\eps}\Pr(|\langle Ax,x\rangle|>s)\\
    &\le 9^n\cdot 2e^{-s^2/4}\\
    &=\exp(\log (9)n + \log(2) - s^2/4).
\end{align*}
We have that $\log (9)n + \log(2) - s^2/4<-n$ when $s^2/4 > n(1+\log(9)) + \log(2)$, or equivalently $s > 2\sqrt{n(1+\log(9)) + \log(2)}$, so it suffices to have $s > 2\sqrt{n(1+\log(9)+\log(2))}$, and so
\[\Pr\left(\|A\|_{\mathrm{op}}>4\sqrt{n(1+\log(9) + \log(2))}\right)<e^{-n}\]
as desired.
\end{proof}

\begin{proof}[Proof of \Cref{mini-application}]
    First note we can encode the graph as an adjacency matrix $A\in\RR^{n\times n}$ with $A_{ii}=0$, $A_{ij}=1$ if there is an edge between nodes $i\neq j$, and $A_{ij}=-1$ otherwise. We will apply \Cref{spectral-main-thm} with the matrix $M = A/(k-1)$ where $k$ is the planted clique size, so we need to verify the conditions of \Cref{spectral-main-thm}. We have $Y=A$, which is a degree $d=1$ product measure with parameter $\nu=\frac{1}{2}$ since each of its entries is deterministically $0$, deterministically $1$ for the planted clique entries, or a single Rademacher random variable with probability $\frac{1}{2}$. Then $M=A/(k-1)$ has entries of degree $D=1$ in $Y=A$. Note that we work with a slightly modified planted distribution where the clique location is fixed, which is equivalent to the original distribution up to a permutation of the vertices, which we can safely ignore since the spectral method is permutation-invariant.

    In the null distribution, all the eigenvalues of $\frac{A}{k-1}$ have absolute value $<\frac{4\sqrt{1+\log(9)+\log(2)}\sqrt{n}}{k-1}$ with probability $>1-e^{-n}$ directly from \Cref{spectral-radius-bound}. To apply \Cref{spectral-main-thm} we will need $\frac{4\sqrt{1+\log(9)+\log(2)}\sqrt{n}}{k-1}<1$, or equivalently $k>4\sqrt{1+\log(9)+\log(2)}\sqrt{n}+1$.

    In the planted distribution, call the set of nodes of the clique $C$ with $|C|=k$. We decompose the adjacency matrix $A$ into the sum of one matrix corresponding to the edges in the planted clique (which is deterministic) $X$, defined by \[X_{ij}=\begin{cases}
        1&i,j\in C,\ i\neq j\\
        0&\text{otherwise}
    \end{cases}\] and one corresponding to the remaining edges, $E$, defined by \[E_{ij}=\begin{cases}
        0&i=j\\
        0&i,j\in C\\
        \text{Rad}(1/2)&\text{otherwise.}
    \end{cases}\] The largest eigenvalue of $X$, $\lambda_1(X)$, is $k-1$ and the rest are $k-1$ instances of $-1$ and $n-k$ instances of $0$ with probability $1$ since it is deterministic. Since $E$ is a symmetric matrix of i.i.d.\ Rademacher random variables with some planted zeroes, by \Cref{spectral-radius-bound} we have that $\|E\|_{\mathrm{op}}\leq 4\sqrt{1+\log(9)+\log(2)}\sqrt{n}=:\Delta$ with probability $\geq1-e^{-n}$.

    Since $X$ and $E$ are both real and symmetric, they are Hermitian, so Weyl's theorem gives us that $\lambda_i(A)\in[\lambda_i(X)-\Delta,\lambda_i(X)+\Delta]$ whenever the bound in \Cref{spectral-radius-bound} holds, so $\lambda_1(A)\in[k-1-\Delta,k-1+\Delta]$ and $\lambda_j(A)\in[-1-\Delta,1+\Delta]$ for $j>1$ with probability $\geq1-e^{-n}$. Then the eigenvalues of $M=\frac{A}{k-1}$ satisfy $\lambda_1(M)\in[1-\Delta_1,1+\Delta_1]$ for $\Delta_1=\frac{\Delta}{k-1}$ and $\lambda_i(M)\in[-\Delta_0,\Delta_0]$ for $\Delta_0=\frac{1+\Delta}{k-1}$. Note that we must slightly relax $\Delta_0$ to account for the $-1$ eigenvalues of $X$, but since we normalize $A$ by dividing by $k-1$, this does not change the asymptotics of the bound.

    We then have all the required conditions for \Cref{spectral-main-thm} except that $\Delta_1<\left(\frac{1-\Delta_0}{24e}\right)^6$ so long as $k-1>\Delta+1$. We can numerically see that this last condition is satisfied as well, so long as $k>c\sqrt{n}$ for some absolute constant $c<7\cdot10^{11}$. Then using our normalized adjacency matrix, we have that there exists a polynomial of degree $O(\log n)$ that strongly separates the null and planted clique distributions when $k>c\sqrt{n}$ by \Cref{spectral-main-thm}.
\end{proof}

\subsection{Application: Spiked Wigner}
\label{sec:wig}

We will again use the polynomial from \Cref{spectral-main-thm}. We have already defined our distributions $\QQ$ and $\PP$ in \Cref{wigner-definition} and, conditional on $x$, both are degree-1 product measures with parameter $\nu=1/2$. We assume throughout that the signal strength $\beta > 1$. We define our $M(Y)=\frac{1}{\beta+\frac{1}{\beta}}\left(\frac{1}{\sqrt{n}}W\right)$ when $Y\sim\QQ$ and $M(Y)=\frac{1}{\beta+\frac{1}{\beta}}\left(\frac{1}{\sqrt{n}}W+\beta xx^\intercal\right)$ when $Y\sim\PP$, both of which are symmetric and are normalized so that we will have $\lambda_{\max}(M(Y))\approx 1$ under $\PP$. Note that both the polynomial from \Cref{spectral-main-thm} and the law of $W$ are rotationally invariant, so without loss of generality we can condition on an arbitrarily fixed $x$ without affecting our analysis. Further, we are in the regime where $n\to\infty$, so we satisfy the asymptotics that would let us use \Cref{spectral-main-thm} so long as we have the proper eigenvalue bounds, which we will present next.

It is well known that the planted distribution has a single outlier eigenvalue whose magnitude exceeds that of all null eigenvalues by a constant margin~\cite{capitaine2009largest}. For our purposes, we need to know this holds with some explicit failure probability that decays quickly enough with $n$, not just $o(1)$. This was the topic of an undergraduate research project carried out by students Avery Li, Phoebe McDonald, and Scott Ruth with mentors Wenzhuo Wu and Alex Wein, as part of the UC Davis Math Lab during Spring 2026~\cite{math-lab}. The next two lemmas come from that report, although we later used ChatGPT to discover results of this type appearing in earlier work: see \cite[Theorem~1.1]{maida2007large}, \cite[Theorem~3.1]{peng2012eigenvalues}, and \cite[Theorem~2.7]{knowles2013isotropic}.

\begin{lemma}\label{wigner-delta-1}
    For any $\epsilon>0$, $$\Pr_\PP[|\lambda_{\max}(M)-1|\geq\epsilon]\leq 2\exp\left(-64\log^4(n)\left(\frac{(\beta-1)^2}{\beta^2+1}\right)\right)$$ for $n$ large enough. This directly gives us the desired bound for the maximum eigenvalue in the planted distribution.
\end{lemma}

\begin{proof}
    For the proof, see Section~6 of~\cite{math-lab}.
\end{proof}

\begin{lemma}\label{wigner-delta-2}
    Fix $\delta=\frac{\log(n)}{\sqrt{n}}$. Then all eigenvalues of $M(Y)$ under the null distribution and all except the maximum eigenvalue of $M(Y)$ under the planted distribution are in the interval $\left(-\frac{2+\delta}{\beta+\frac{1}{\beta}},\frac{2+\delta}{\beta+\frac{1}{\beta}}\right)$ with probability $\geq1-4\exp(-(\log n)^2/4)$.
\end{lemma}

\begin{proof}
    Under the null distribution, Proposition 8.14 of~\cite{bds-book} gives us that $$\Pr\left(\lambda_{\max}(M)\geq \frac{2+\delta}{\beta+\frac{1}{\beta}}\right)=\Pr(\lambda_{\max}(W)\geq 2\sqrt{n}+\delta\sqrt{n})\leq2\exp(-\frac{(\delta\sqrt{n})^2}{4})=2\exp(-(\log n)^2/4).$$

    By Weyl's interlacing theorem, we have that $$\lambda_n\left(\frac{1}{\sqrt{n}}W\right)\leq \lambda_n\left(\frac{1}{\sqrt{n}}W+\beta xx^\intercal\right)\leq \lambda_2\left(\frac{1}{\sqrt{n}}W+\beta xx^\intercal\right)\leq \lambda_1\left(\frac{1}{\sqrt{n}}W\right),$$ which combines with the bound above and the symmetry of the Wigner matrix about $0$ to give us the desired bound for the non-maximal eigenvalues of the planted distribution. For more details, see Section~2 of~\cite{math-lab}.
\end{proof}

\begin{proof}[Proof of \Cref{wigner-theorem}]
    Using \Cref{wigner-delta-1} and \Cref{wigner-delta-2}, we can pick $$\Delta_0=\frac{2+\frac{\log n}{\sqrt{n}}}{\beta+\frac{1}{\beta}}$$ and $$\Delta_1=\frac{1}{2}\left(\frac{1-(2+\frac{\log n}{\sqrt{n}})/(\beta+\frac{1}{\beta})}{24e}\right)^6<\left(\frac{1-\Delta_0}{24e}\right)^6.$$

    These hold simultaneously with probability \[\geq 1-2\exp\left(-64\log^4(n)\left(\frac{(\beta-1)^2}{\beta^2+1}\right)\right)-4\exp(-(\log n)^2/4),\] and for sufficiently large $n$ this is $\geq1-\frac{1}{2}\left(\frac{1}{18}\right)^{\frac{8}{1-\Delta_0}\log n}$, which is the probability requirement to apply \Cref{spectral-main-thm}. Then these bounds and the definitions at the start of \Cref{sec:wig} satisfy all of the conditions to let us apply \Cref{spectral-main-thm}, which means there exists a polynomial of degree $\leq\frac{8}{1-\frac{2+(\log(n)/\sqrt{n})}{\beta+1/\beta}}\log n=O(\log n)$ that strongly separates $\PP$ and $\QQ$ as desired.
\end{proof}

\appendix
\input{gpt}

\phantomsection
\addcontentsline{toc}{section}{References}

\bibliographystyle{alpha}
\bibliography{references}

\end{document}

%% file: intro.tex
\section{Introduction}
A central goal of high-dimensional statistics is to detect or recover a planted structure buried in random noise. Popular examples include community structure planted in a random graph or low-rank structure planted in a random matrix, just to name a few. A common phenomenon in these settings is the presence of a \emph{statistical-computational} gap: all known \emph{computationally efficient} (i.e., polynomial-time) algorithms have suboptimal statistical performance, requiring a higher signal-to-noise ratio than is information-theoretically necessary. Are these gaps fundamental or are there better algorithms waiting to be discovered? Resolving this question definitively is beyond the reach of current techniques in average-case complexity theory, but various frameworks have emerged for predicting and explaining the onset of computational hardness in statistics, including sum-of-squares, statistical queries, and low-degree polynomials. For example, see~\cite{wu-xu-survey,ld-notes,disordered-insights,kz-notes,ld-survey,zadik-notes}.

In this work, our focus is on the study of low-degree polynomials as a restricted class of algorithms for statistical inference. This line of inquiry first arose from~\cite{pcal,sos-detect,HS-bayesian,hopkins-thesis} (see also the surveys~\cite{ld-notes,ld-survey}). Low-degree polynomials tend to capture the leading algorithmic approaches used in high-dimensional statistics, and the breaking point for this class of algorithms tends to coincide with conjectured computational barriers. A \emph{low-degree lower bound} proves that the class of low-degree polynomials \emph{fails} to solve a particular task, which rules out various popular approaches and may be seen as an indication that the task is fundamentally hard.

We consider the basic setting of \emph{hypothesis testing}, noting in passing that low-degree polynomials have also been used to study other types of tasks: \emph{estimation}~\cite{SW-estimation}, \emph{optimization}~\cite{ld-opt}, and refutation~\cite{sk-cert,coloring-clique}. Suppose our aim is to distinguish two distributions $\PP = \PP_n$ and $\QQ = \QQ_n$, where $n$, a positive integer, is some notion of problem size. A motivating example is the classical \emph{planted clique} problem~\cite{kucera-coloring,jerrum1992large,kucera1995,alon-clique}: the ``null'' distribution $\QQ$ is the Erd\H{o}s--R\'{e}nyi random graph $G(n,1/2)$ on $n$ vertices, while the ``planted'' distribution $\PP$ is generated in two steps: first draw a random graph from $G(n,1/2)$ and then create a clique (fully connected subgraph) on $k$ of the $n$ vertices, chosen at random. Our objective of interest will be \emph{strong detection}: given a sample $Y$ drawn from either $\PP$ or $\QQ$, decide --- with a \emph{high probability} of success --- which distribution generated $Y$. In other words, a successful test should output ``$\PP$'' with probability $1-o(1)$ on input $Y \sim \PP$ and should output ``$\QQ$'' with probability $1-o(1)$ on input $Y \sim \QQ$, in the limit $n \to \infty$. The planted clique problem is well known for its statistical-computational gap: polynomial-time algorithms for strong detection are known only when $k = \Omega(\sqrt{n})$~\cite{alon-clique}. In contrast, strong detection is \emph{statistically} possible when $k \ge (2+\Omega(1)) \log_2(n)$ using an exhaustive search over vertex-subsets of size $\Theta(\log n)$, which takes quasipolynomial time $n^{O(\log n)}$.

To consider low-degree polynomials as algorithms for the testing problem, $\PP$ and $\QQ$ should be distributions over $\RR^N$ for some $N = N_n$. In the planted clique example, a random graph can be encoded as an element of $\{0,1\}^N$ where $N = \binom{n}{2}$. When we refer to a degree-$D$ polynomial for some $D = D_n$, we mean a multivariate polynomial $f: \RR^N \to \RR$ of degree (at most) $D$, or more precisely a sequence $f = f_n$ of such polynomials, one for each problem size $n$. We will consider a polynomial to be a successful distinguisher if it achieves \emph{strong separation}, defined as follows.

\begin{definition}[Strong separation, as defined by \cite{fp}]\label{strong-sep}
    A polynomial $f:\RR^N\to\RR$ is said to \emph{strongly separate} distributions $\PP$ and $\QQ$ if
    \[ \sqrt{\max\left\{\Vop_{Y\sim \PP}[f(Y)],\Vop_{Y\sim \QQ}[f(Y)]\right\}}=o\left(\left|\Ex_{Y\sim \PP}[f(Y)]-\Ex_{Y\sim \QQ}[f(Y)]\right|\right). \]
\end{definition}

Note that by Chebyshev's inequality, strong separation implies strong detection via thresholding $f$ at the appropriate cutoff (say, the midpoint between the two means). In the planted clique example, the total number of edges in the graph is a degree-1 polynomial and the number of triangles in the graph is a degree-3 polynomial; both of these achieve strong separation when $k = \omega(\sqrt{n})$. We will view polynomials as algorithms, with the degree of the polynomial serving as a measure of the algorithm's complexity. Heuristically, degree is a proxy for runtime: the class of polynomial-time algorithms is expected to be more powerful than the class of degree-$O(1)$ polynomials but less powerful than the class of degree-$O(\log n)$ polynomials. For super-polynomial runtimes, degree $D$ corresponds to runtime $n^{\tilde\Theta(D)}$ --- where $\tilde\Theta$ may hide a polylogarithmic factor in $n$ --- which is roughly the time needed to evaluate a degree-$D$ polynomial term-by-term. By now we have discovered that for a wide variety of high-dimensional testing problems, polynomial degree appears to track (the best known) runtime in this way. However, as we move away from the style of distributions $\PP,\QQ$ that ``naturally'' arise in high-dimensional statistics, the heuristic may fail. We refer to~\cite[Section~6]{ld-survey} or~\cite{quasi-false,poly-false} for further discussion of both successes and limitations of the low-degree framework.

Low-degree lower bounds are now widespread in various statistical models, showing that in the conjectured ``hard'' regime (e.g., $k \le n^{1/2-\Omega(1)}$ for planted clique) low-degree polynomials --- say of some degree $\omega(\log n)$, or perhaps even higher --- fail to achieve strong separation. Generally these lower bounds are proven by analyzing the degree-$D$ \emph{advantage},
\[ \Adv_{\le D} := \sup_{f \,:\, \deg(f) \le D} \frac{\EE_{Y \sim \PP}[f(Y)]}{\sqrt{\EE_{Y \sim \QQ}[f(Y)^2]}}, \]
or a conditional variant where $\PP$ is modified to exclude rare events. If the (conditional) advantage is $O(1)$, this rules out strong separation by any degree-$D$ polynomial. For these lower bounds to be most meaningful, we ought to also verify the corresponding \emph{upper bounds}: for instance, in the ``easy'' regime where poly-time algorithms are known, there should also be a degree-$O(\log n)$ polynomial that succeeds. The purpose here is not to find new or better algorithms --- a degree-$O(\log n)$ polynomial need not imply a poly-time algorithm --- but rather to stress-test the degree-runtime correspondence and assure ourselves that low-degree polynomials aren't just failing in \emph{all} regimes.

In this work we will prove some low-degree upper bounds that were previously missing from the literature. A subtle but key point here is that we will insist on proving that a polynomial achieves \emph{strong separation} --- rather than some other notion of success --- so that our upper bounds are compatible with the existing lower bounds. This makes our job more difficult because establishing strong separation is often more arduous than showing $\Adv_{\le D} = \omega(1)$ or showing that strong detection is achieved by thresholding some polynomial. We take a moment to clarify why we deem these other types of ``upper bounds'' to be unsatisfactory (see also Section~4 of~\cite{ld-survey}).

\begin{itemize}

\item First, it is possible to have $\Adv_{\le D} = \omega(1)$ even when the problem is hard (or even statistically impossible), if the numerator of $\Adv_{\le D}$ is dominated by a rare event (hence the need for a \emph{conditional} $\Adv_{\le D}$ in some cases). Thus, the behavior of $\Adv_{\le D}$ does not reliably track hardness, even in some very classical models (e.g.~\cite{fp,subhyp,correlated-er}).

\item Second, thresholding a polynomial --- equivalently, a \emph{PTF (polynomial threshold function) test} --- is certainly a natural way to define success, but we don't currently have broadly applicable tools to prove lower bounds against PTF tests. Notably there is some recent work proving PTF lower bounds in certain settings~\cite{ptf-ngca,ptf-random-lifts} (see also~\cite{rigorous-low-degree,chen-li-planted-subgraphs}), but these results are not as widespread as the ``standard'' lower bounds that use $\Adv_{\le D}$.

\item Finally, an aesthetic reason to consider strong separation is its analogy to mean squared error, which is a natural way to formulate success for low-degree \emph{estimation} problems~\cite{SW-estimation}.

\end{itemize}

While proving stronger lower bounds is certainly an important direction, our perspective here is different: we take strong separation as the definition of success and explore whether this is a good definition, by verifying some basic upper bounds that are ``expected'' to hold but have never been proven. These upper bounds are important because they help amass evidence that ``strong separation by low-degree polynomials'' is a powerful model of computation that captures known algorithms, making the associated lower bounds more meaningful.

\subsection{Our Contributions}
\label{sec:contributions}

The main text is adapted from the undergraduate thesis of the first author (Alan Buckser) advised by the second author (Alex Wein) at UC Davis, completed in Spring 2026 without the help of AI. The version presented here used AI only in the final stages to find and correct minor errors. The original thesis contained some open problems that can now be answered using AI, so we include some additional AI-assisted proofs (using ChatGPT~6 Astra) in the appendices, together with some remarks that provide commentary on the key insights. We now summarize all contents of the paper.

\paragraph{Planted clique in the hard regime.}

For planted clique, low-degree upper bounds in the literature show strong separation by degree-$O(\log n)$ polynomials in the ``easy'' regime where poly-time algorithms are known. This is an important ``sanity check'' to make sure the heuristic degree-runtime correspondence is not violated. Our first result establishes such an upper bound in the ``hard'' regime, capturing the behavior of a quasipolynomial-time exhaustive search.

There is a simple quasipolynomial-time algorithm for strong detection whenever $k$ exceeds $2\log_2(n)$: use brute-force search to check if there exists a clique of size slightly larger than $2\log_2(n)$, i.e., larger than any naturally occurring clique in $G(n,1/2)$. We show that this idea can be made into a degree-$O(\log^2 n)$ polynomial that achieves strong separation as long as $k\geq (4\lceil\log_2(n)\rceil)^2$ (\Cref{main-result}). This covers ``most'' of the hard regime $2 \log_2(n) < k \ll \sqrt{n}$. A strengthening of this result is discussed in the AI-assisted results below. We also remark that concurrent work~\cite[Theorem~3.7]{kunisky2027improved} gives a degree-$O(\log^2 n)$ upper bound in part of the hard regime, $k \ge n^{1/2-\delta_0}$ for some absolute constant $\delta_0 > 0$. It is known that degree $O(\log^2 n)$ is essentially the best possible in the hard regime: for $k \le n^{1/2-\epsilon}$ with fixed $\epsilon > 0$, strong separation is impossible with any degree $o(\log^2 n)$~\cite[Lemma~13]{mardia2024lowdegree}.

\paragraph{Spectral methods.}

One reason why low-degree polynomials are an important class of algorithms is their ability to capture spectral methods, meaning algorithms that perform detection by thresholding the leading eigenvalue of some matrix constructed from the input. Heuristically, it is well known that the polynomial $\Tr(A^{2p}) = \sum_i\lambda_i(A)^{2p}$ can approximately access the largest absolute eigenvalue $\max_i|\lambda_i(A)|$, since the largest term in the sum will dominate when $p$ is large enough. We make this idea rigorous by showing that any successful spectral method satisfying certain technical conditions implies a polynomial achieving strong separation, although we use a different polynomial from the one above (\Cref{spectral-main-thm}). The polynomial has degree logarithmic in the matrix dimension. This result can be seen as a strengthening of~\cite[Theorem~4.4]{ld-notes}, which shows that a successful spectral method implies $\Adv_{\le D} = \omega(1)$.

Specializing this result to the setting of planted clique (now in the ``easy'' regime), we show there is a degree-$O(\log n)$ polynomial achieving strong separation provided that $k\geq c\sqrt n$ for some absolute constant $c>0$ (\Cref{mini-application}). This improves upon the condition $k=\omega(\sqrt n)$ that can be obtained easily by analyzing the total edge count, a degree-1 polynomial. However, we discovered via AI that our conclusion for planted clique was obtained already by~\cite[Lemma~5.2]{yu2025counting}, and in fact a stronger result is known beyond what the vanilla spectral method can achieve: for any fixed $\epsilon>0$, Kunisky and Mao~\cite[Theorem~1.22]{kunisky2027improved} obtain strong separation when $k\ge\epsilon\sqrt n$ at arbitrarily slowly growing degree. 

We also give another application of our spectral theorem in the spiked Wigner model (\Cref{wigner-theorem}), showing strong separation above the sharp ``BBP'' threshold where spectral methods begin to succeed.

We note that independent work~\cite{zhang2026eigenvalue} also studies the spiked Wigner setting and gives sharp results on approximating the leading eigenvalue by a polynomial. Relatedly,~\cite{chen-li-spectral-tests} shows under some conditions that low-degree hardness implies failure of all eigenvalue-based tests.

\paragraph{AI-assisted results.}

The appendices contain additional AI-assisted proofs resolving several open problems posed in the original thesis. Appendix~\ref{app:gpt-log-clique} sharpens the planted clique result in the hard regime, showing strong separation by a degree-$O(\log^2 n)$ polynomial whenever $k\geq(2+\epsilon)\log_2(n)$ for any fixed $\epsilon>0$. We also give low-degree upper bounds for a variant of sparse PCA in the spiked Wigner model (Appendix~\ref{app:gpt-sparse}), and for tensor PCA (Appendix~\ref{app:gpt-tensor}). Notably, these last two examples achieve the expected degree-runtime correspondence for higher runtimes of the form $\exp(O(n^\delta))$ for fixed $\delta \in (0,1)$.

%% file: gpt.tex
\section*{Statement on AI Usage}
\addcontentsline{toc}{section}{Statement on AI Usage}

As explained in \Cref{sec:contributions}, the content from this point onwards contains results that were generated with the help of AI, namely ChatGPT~6 Astra. They have been verified by the human authors and edited for clarity. In contrast, the main body of the paper before this point was essentially written by humans, only using AI in the final stages to find and correct minor errors.

\section{Planted Cliques of Size \texorpdfstring{$(2+\epsilon)\log_2 n$}{(2+epsilon) log2 n}}
\label{app:gpt-log-clique}

We consider the planted clique model of \Cref{null-defn,planted-defn}.
Under $\mathbb Q$, every edge is present independently with probability
$1/2$.  Under $\mathbb P_C$, all edges within a fixed set
$C\subseteq[n]$ of size $|C|=k$ are present, and every other edge is present
independently with probability $1/2$.  The planted distribution
$\mathbb P$ draws $C$ uniformly at random and then draws a sample from $\mathbb P_C$.
We will see that the unsigned clique count achieves strong separation as soon as $k$ exceeds $2\log_2 n$ by any fixed multiplicative factor. This essentially reaches the information-theoretic threshold~\cite{ACV14} using a degree-$O(\log^2 n)$ polynomial.

\begin{remark}[Connection to the main text]
\Cref{thm:gpt-log-clique} below simplifies the proof and strengthens
the conclusion of \Cref{main-result} from the main text. There we used the unsigned
count of $k'$-cliques and required $k$ to be somewhat larger: $k \ge (k')^2$. We will see below that the same polynomial works even without a separation between $k$ and $k'$. The key simplification is in the planted second moment. Our original proof of
\Cref{planted-variance} keeps track of the full overlap pattern among
the two candidate sets $S_1,S_2$ and the planted set $C$, as illustrated
in \Cref{venn}. The key insight provided by AI is that it suffices to work with the single parameter $v:=|(S_1\cup S_2)\setminus C|$, instead of optimizing over all possible overlap patterns.
\end{remark}

\begin{theorem}\label{thm:gpt-log-clique}
Fix $\epsilon>0$, set
\[
    k'=\left\lceil(2+\epsilon)\log_2 n\right\rceil,
\]
and suppose $k'\le k\le n$.  There is a polynomial $f$ of degree $\binom{k'}{2}=O(\log^2 n)$ in the edge
indicator variables, such that
\begin{equation}\label{eq:gpt-log-clique-conclusion}
    \mathbb E_{\mathbb Q}f^2=o(1),
    \qquad
    \sup_{C\subseteq[n]:\,|C|=k}
        \mathbb E_{\mathbb P_C}(f-1)^2=o(1).
\end{equation}
The bounds hold uniformly over all $k$ in the range $k'\le k\le n$. In particular, $f$ strongly separates $\mathbb P$ and $\mathbb Q$.
\end{theorem}

\subsection{Construction of the Polynomial}
\label{sec:gpt-log-clique-construction}

Let $A_{ij}\in\{0,1\}$ be the edge indicators.  For each $k'$-element
set $S\subseteq[n]$, the product of its edge indicators equals one
precisely when $S$ is a clique.  The polynomial from \Cref{poly-defn},
\[
    f_{k'}(A)=\sum_{S\subseteq[n]:\,|S|=k'}
                   \prod_{\{i,j\}\subseteq S}A_{ij},
\]
counts all $k'$-cliques and has degree $\binom{k'}{2}$.
Under $\mathbb P_C$, the $k'$-subsets of $C$ contribute exactly
$B=\binom{k}{k'}$ to this count.  Dividing by this deterministic
contribution, we define the normalized polynomial
\begin{equation}\label{eq:gpt-log-clique-polynomial}
    f(A)=\frac{f_{k'}(A)}B,
    \qquad B=\binom{k}{k'}.
\end{equation}
The polynomial depends on $n,k,\epsilon$ but not on $C$.
To prove \eqref{eq:gpt-log-clique-conclusion}, it remains to show that
the additional cliques have a negligible second moment under the
planted law, and that the full count has a negligible second moment
under the null.

\subsection{Proof of Strong Separation}
\label{sec:gpt-log-clique-separation}

The square of a clique count is a sum over ordered pairs of vertex
sets.  We group these pairs by the number of distinct vertices outside
the planted clique.  Each such vertex requires at least $k'-1$ random
edges, and this is enough to offset the number of choices of the
outside vertices.  All calculations under the planted law are
conditional on a fixed $C$.

\paragraph{The planted second moment.}
For a $k'$-element set $S$, write
$I(S)=\prod_{\{i,j\}\subseteq S}A_{ij}$.  Since $I(S)=1$ whenever
$S\subseteq C$, we have
\begin{equation}\label{eq:gpt-log-clique-planted-expansion}
    \mathbb E_{\mathbb P_C}(f-1)^2
      =\frac1{B^2}
        \sum_{\substack{|S_1|=|S_2|=k'\\
                        S_1\not\subseteq C,\ S_2\not\subseteq C}}
                   \mathbb E_{\mathbb P_C}[I(S_1)I(S_2)].
\end{equation}
Fix a pair in this sum and put
\[
    v=|(S_1\cup S_2)\setminus C|.
\]
Each of these $v$ outside vertices belongs to at least one of the two
$k'$-sets, so it is incident to at least $k'-1$ edges required for both
sets to be cliques.  Every edge incident to an outside vertex is random
under $\mathbb P_C$.  An edge is counted at most twice in this incidence
count, so at least $v(k'-1)/2$ distinct random edges must be present.
Their independence gives
\begin{equation}\label{eq:gpt-log-clique-pair-probability}
    \mathbb E_{\mathbb P_C}[I(S_1)I(S_2)]
          \le2^{-v(k'-1)/2}.
\end{equation}

There are at most $n^v$ ways to choose the outside vertices and $3^v$
ways to assign each one to $S_1\setminus S_2$, $S_2\setminus S_1$,
or $S_1\cap S_2$.  For a fixed assignment, let
$a=|S_1\setminus C|$ and $b=|S_2\setminus C|$.
The inside vertices can then be chosen in
$\binom{k}{k'-a}\binom{k}{k'-b}$ ways.  For $0\le a\le k'$ and $k\ge k'$,
\[
    \frac{\binom{k}{k'-a}}{\binom{k}{k'}}
       =\prod_{j=0}^{a-1}\frac{k'-j}{k-k'+j+1}\le (k')^a.
\]
The same inequality holds with $b$ in place of $a$, and $a+b\le2v$.
Consequently, the number of pairs with a given value of $v$, divided
by $B^2$, is at most $(3n(k')^2)^v$.
Invalid assignments may be included in this count, which only
increases the bound.

Combining this count with
\eqref{eq:gpt-log-clique-planted-expansion} and
\eqref{eq:gpt-log-clique-pair-probability} gives
\begin{equation}\label{eq:gpt-log-clique-planted-bound}
    \mathbb E_{\mathbb P_C}(f-1)^2
       \le\sum_{v=1}^{2k'}a_n^v
       \le\frac{a_n}{1-a_n},
    \qquad a_n=3n(k')^2\,2^{-(k'-1)/2},
\end{equation}
where the last inequality holds whenever $a_n<1$.
Since $k'\ge(2+\epsilon)\log_2 n$,
\[
    a_n\le3\sqrt2\,(k')^2n^{-\epsilon/2}
         =O((\log n)^2n^{-\epsilon/2})=o(1).
\]
This proves the planted bound uniformly in both $C$ and $k\ge k'$.

\paragraph{The null second moment.}
Under $\mathbb Q$, expand
$\mathbb E_{\mathbb Q}f_{k'}^2=\sum_{|S_1|=|S_2|=k'}
\mathbb E_{\mathbb Q}[I(S_1)I(S_2)]$ and put
$v=|S_1\cup S_2|$, so $k'\le v\le2k'$.
Now every vertex in the union is incident to at least $k'-1$ required
edges, all of which are random.  The same incidence argument bounds
the probability for a pair by $2^{-v(k'-1)/2}$.
Choosing the union and assigning each vertex to one of the three
membership classes gives at most $n^v3^v$ ordered pairs.
Thus, with $b_n=3n2^{-(k'-1)/2}$,
\begin{equation}\label{eq:gpt-log-clique-null-bound}
    \mathbb E_{\mathbb Q}f^2
       \le\frac1{B^2}\sum_{v=k'}^{2k'}b_n^v
       \le\frac{b_n^{k'}}{1-b_n}=o(1).
\end{equation}
Here $B\ge1$, and
$b_n\le3\sqrt2n^{-\epsilon/2}=o(1)$.

\paragraph{Conclusion.}
Averaging \eqref{eq:gpt-log-clique-planted-bound} over the location
$C$ proves $\mathbb E_{\mathbb P}(f-1)^2=o(1)$.
Together with \eqref{eq:gpt-log-clique-null-bound}, this implies
\[
    \mathbb E_{\mathbb P}f-\mathbb E_{\mathbb Q}f=1+o(1),
    \qquad
    \max\{\operatorname{Var}_{\mathbb P}(f),
          \operatorname{Var}_{\mathbb Q}(f)\}=o(1).
\]
These are the required strong separation bounds and complete the proof
of \Cref{thm:gpt-log-clique}.

\section{Sparse PCA in the Spiked Wigner Model}
\label{app:gpt-sparse}

We consider the spiked Wigner formulation of sparse PCA, studied for
example in~\cite{deshpande2014information,lesieur2015phase,lelarge2019fundamental,subexp-sparse}. We use the Wigner normalization of \Cref{wigner-definition}: the
off-diagonal entries of $W$ are independent $\mathcal{N}(0,1)$ variables and
$W_{ji}=W_{ij}$.  We observe
\[
    \mathbb Q:\quad Y=\frac1{\sqrt n}W,
    \qquad
    \mathbb P_x:\quad Y=\frac1{\sqrt n}W+\beta xx^{\intercal}.
\]
Our polynomial will not use the diagonal entries. The spike has exactly $k$ nonzero entries:
for a set $C\subseteq[n]$ of size $k$ and signs $\sigma_i\in\{-1,1\}$,
\[
    x_i=\begin{cases}\sigma_i/\sqrt k,&i\in C,\\0,&i\notin C.\end{cases}
\]
The planted law may be any mixture of these spikes, independently of
$W$.

\begin{theorem}\label{thm:gpt-sparse}
There is an absolute constant $C_0>0$ such that the following holds.
Suppose $n\ge4$, $2\le k\le n$, and $\beta>0$ satisfies
\begin{equation}\label{eq:gpt-sparse-parameters}
    \beta^2 n\ge C_0 k\log n.
\end{equation}
Then there is a polynomial $f$ in the off-diagonal entries of
$Y$, depending only on $n,k,\beta$, with
\begin{equation}\label{eq:gpt-sparse-conclusion}
    \deg f=O\left(\log n+\frac{k^2\log^2 n}{\beta^2n}\right),
    \qquad
    \mathbb E_{\mathbb Q}f^2\le n^{-4},
    \qquad
    \sup_x\mathbb E_{\mathbb P_x}(f-1)^2\le100n^{-4}.
\end{equation}
Consequently, $f$ strongly separates $\mathbb Q$ from any mixture of the
planted laws $\mathbb P_x$.
\end{theorem}

For example, if $\beta\in(0,1)$ is fixed, $k\to\infty$, and
$k=o(n/\log n)$, then the degree is
$O(\log n+(k^2/n)\log^2 n)$. In particular, for
$k=n^{\alpha+o(1)}$ with fixed $1/2<\alpha<1$, the degree is
$n^{2\alpha-1+o(1)}$. This degree is optimal due to known low-degree lower bounds, and under the degree--runtime correspondence discussed
in the introduction, it also matches the best known runtime
$\exp(n^{2\alpha-1+o(1)})$ in this regime~\cite{subexp-sparse,dorsi2020sparse,novikov2023sparse}. The condition~\eqref{eq:gpt-sparse-parameters}
is information-theoretically necessary, up to logarithmic factors; see Theorem~57 of~\cite{brennan2018reducibility} and the discussion following its proof. In the case where $k$ is proportional to $n$, concurrent work~\cite[Appendix~E]{FJSW26} gives a degree-$O(n)$ upper bound for the estimation (rather than detection) problem.

\begin{remark}[Proof strategy and relation to prior work]
Roughly speaking, the polynomial will simulate the algorithm of~\cite{subexp-sparse}, based on exhaustive search over sparse $\{0,\pm 1\}$-valued vectors of some sparsity $\ell \le k$. To get a detection algorithm, it is enough to threshold the largest quadratic form $v^{\intercal} Y v$ where $v$ ranges over these $\ell$-sparse candidates. For a ``good'' $v$ whose support lies inside that of the true $x$ with matching signs, the quadratic form will be larger than \emph{any} quadratic form that appears under the null distribution. For strong separation, a key difficulty is controlling the contribution from ``nearly-good'' $v$ that overlap partially with $x$. The strategy will be to construct a polynomial $F_v(Y)$ that approximates the indicator that $v$ is good, and then sum these over $v$. To weed out the nearly-good vectors, $F_v(Y)$ will be the product of $\ell$ different polynomials, one for each element in the support of $v$, whose job is to reject elements outside the support of $x$ or with inconsistent signs.
\end{remark}

\subsection{Construction of the Polynomial}
\label{sec:gpt-sparse-construction}

Set $d=\lceil1000\log n\rceil$. We consider candidate signed supports of size
\[
    \ell=1+\left\lceil\frac{16dk^2}{\beta^2 n}\right\rceil.
\]
This ensures $\ell \ge 2$. We will also verify $\ell\le k$: this is equivalent to $\beta^2 n\ge16dk^2/(k-1)$, and since $k^2/(k-1)\le2k$ for $k\ge2$
and $d=O(\log n)$, this follows from \eqref{eq:gpt-sparse-parameters}
for a sufficiently large absolute constant $C_0$.

Let
\[
    \mathcal V_\ell=\{v\in\{0,\pm1\}^n:|\operatorname{supp}(v)|=\ell\}.
\]
For $v\in\mathcal V_\ell$, write $S=\operatorname{supp}(v)$ and assign each $i\in S$ the score
\begin{equation}\label{eq:gpt-sparse-local}
    T_i(v)=\frac{k}{\beta(\ell-1)}
             \sum_{j\in S\setminus\{i\}}v_iv_jY_{ij}.
\end{equation}
Under the null, every score has mean zero. Under the planted law, for a candidate $v$ where
$S\subseteq C$ and the signs of $v$ agree with $\sigma$ up to a global
sign, every score has mean one. For every other candidate $v$, at least one
score has mean in $[-1,0]$, as we verify in the proof below. We therefore
want a polynomial that is close to zero on $[-1,0]$ and close to one near $1$,
even after adding Gaussian noise. Set
\begin{equation}\label{eq:gpt-sparse-gate}
    p_d(u)=\sum_{h=\lfloor d/2\rfloor+1}^d\binom dh z^h(1-z)^{d-h},
    \qquad z=\frac{u+2}{5}.
\end{equation}
When $z\in[0,1]$, this is the probability that a $\mathrm{Bin}(d,z)$
random variable exceeds $d/2$. The affine change of variable sends
$u\in[-1,0]$ to $z\le2/5$ and $u=1$ to $z=3/5$.
We multiply the tests for the individual vertices:
\[
    F_v(Y)=\prod_{i\in S}p_d(T_i(v)).
\]
There are exactly $B=2\binom k\ell$ good choices for $v$.  We therefore set
\begin{equation}\label{eq:gpt-sparse-polynomial}
    f(Y)=\frac1B\sum_{v\in\mathcal V_\ell}F_v(Y),
    \qquad B=2\binom k\ell.
\end{equation}
Every $T_i(v)$ is linear in $Y$, so $\deg f\le d\ell$.  Since
$\ell\le2+16dk^2/(\beta^2n)$ and $d=O(\log n)$, this gives the
degree bound in \eqref{eq:gpt-sparse-conclusion}.

\begin{remark}[Connection to the main text]
\label{rem:binomial-threshold}
The binomial tail in \eqref{eq:gpt-sparse-gate} is equivalent to the threshold
polynomial $\tau_{a,b}(z)$ from the proof of \Cref{spectral-poly-result},
with $a=\lfloor d/2\rfloor$ and $b=d-a-1$. Indeed, differentiating the
sum in $z$ gives $d\binom{d-1}{a}z^a(1-z)^b$, and both polynomials
vanish at zero. The probabilistic interpretation used here is an instance of Bernstein
approximation~\cite{Bernstein12}; see also~\cite[Section~2]{GP03},
\cite[Claim~4.3]{DGJSTV10}, and~\cite[Section~4.7]{Zhao24}.
\end{remark}

\subsection{Proof of Strong Separation}
\label{sec:gpt-sparse-separation}

For $1\le s<\infty$, write
$\|Z\|_{s,\nu}=(\mathbb E_\nu|Z|^s)^{1/s}$, omitting $\nu$ when clear from context. We first bound the fourth moments of the individual vertex tests.

\begin{lemma}[Moments of the univariate polynomial]\label{lem:gpt-sparse-gate}
Suppose $d\ge1$ is an integer and $a^2\ge16d$. With
$\eta_d=4e^{-d/200}$ and $G\sim\mathcal N(0,1)$, we have
\begin{align}
    \sup_{u\in[-1,1]}\|p_d(u+G/a)\|_4&\le1+\eta_d,
        \label{eq:gpt-sparse-gate-all}\\
    \sup_{u\in[-1,0]}\|p_d(u+G/a)\|_4&\le\eta_d,
        \label{eq:gpt-sparse-gate-zero}\\
    \|p_d(1+G/a)-1\|_4&\le\eta_d.
        \label{eq:gpt-sparse-gate-one}
\end{align}
\end{lemma}

\begin{proof}
By symmetry take $a>0$. Fix $u\in[-1,1]$ and write $X=u+G/a$.
On $|G|\le a/4$, we have $X\in[-2,3]$. If $u\le0$, then
$X\le1/4$ and the binomial success probability $(X+2)/5$ is at most
$9/20$. If $u=1$, then $X\ge3/4$ and the success probability is at
least $11/20$. Hoeffding's inequality therefore bounds $p_d(X)$ in
the first case and $1-p_d(X)$ in the second by $e^{-d/200}$.

Throughout $[-2,3]$, both $p_d$ and $1-p_d$ lie in $[0,1]$.
Thus the event $X\in[-2,3]$, $|G|>a/4$ contributes at most
$\Pr(|G|>a/4)^{1/4}\le 2^{1/4}e^{-a^2/128}$ to either error norm.

Finally, outside $[-2,3]$, write $z=(X+2)/5$. Taking absolute values in the binomial sum
\eqref{eq:gpt-sparse-gate} or its complementary sum bounds both
$|p_d(X)|$ and $|1-p_d(X)|$ by
$(|z|+|1-z|)^d=(|2X-1|/5)^d$.
On this event $|G|/a>1$, so $|2X-1|\le3+2|G|/a\le5|G|/a$.
The contribution to either norm is at most
\[
    \left(\frac{\|G\|_{4d}}{a}\right)^d
    \le\left(\frac{2\sqrt d}{a}\right)^d\le2^{-d},
\]
where we used $\mathbb E G^{4d}=(4d-1)!!\le(4d)^{2d}$.
Adding the three contributions gives
$e^{-d/200}+2^{1/4}e^{-a^2/128}+2^{-d}\le\eta_d$,
proving \eqref{eq:gpt-sparse-gate-zero} and \eqref{eq:gpt-sparse-gate-one}.
For any $u\in[-1,1]$, the bound on $[-2,3]$ and the same outside
estimate give $\|p_d(X)\|_4\le1+2^{-d}$.
\end{proof}

For our choice of $d$, we have $\eta_d\le 4n^{-5}\le n^{-4}$ since $n\ge4$. To control products of the vertex tests, we use the following special case of Finner's generalized H\"older
inequality~\cite{finner1992generalization}; see
also~\cite[Theorem~2.1]{pelekis2015holder}.

\begin{lemma}[Finner's inequality]\label[lemma]{lem:gpt-finner}
Let $X_1,\ldots,X_N$ be independent random variables. For each $i\in[m]$,
let $A_i\subseteq[N]$ and let $F_i=f_i((X_j)_{j\in A_i})$, where $f_i$
is measurable and real-valued.
Suppose each coordinate $j\in[N]$ belongs to at most $r$ of the sets
$A_i$, where $r\ge1$ is an integer. Then, for every $1\le p<\infty$
such that $\|F_i\|_{rp}<\infty$ for all $i$,
\[
    \left\|\prod_{i=1}^m F_i\right\|_p
    \le \prod_{i=1}^m\|F_i\|_{rp}.
\]
\end{lemma}

Fix a candidate vector $v \in \mathcal V_\ell$ with support $S$ and put $\eta=n^{-4}$.
Under either $\mathbb Q$ or a fixed $\mathbb P_x$, the entries
$(Y_{ij})_{i<j}$ are independent, and each entry with $i,j\in S$ occurs
in just two scores, $T_i(v)$ and $T_j(v)$. Applying
\Cref{lem:gpt-finner} with $r=p=2$ gives, for measurable functions $h_i$
with finite fourth moments,
\begin{equation}\label{eq:gpt-sparse-product}
    \left\|\prod_{i\in S} h_i(T_i(v))\right\|_2
    \le \prod_{i\in S}\|h_i(T_i(v))\|_4.
\end{equation}

By \eqref{eq:gpt-sparse-local}, each $T_i(v)$ is Gaussian with mean
$u_i=\mathbb E T_i(v)$ and variance $a^{-2}$, where
$a^2=\beta^2n(\ell-1)/k^2\ge16d$. Hence
\Cref{lem:gpt-sparse-gate} applies to each factor.

Under $\mathbb Q$, all $u_i=0$.  Under $\mathbb P_x$, put
$\xi_i=v_i\sigma_i$ for $i\in S\cap C$ and $\xi_i=0$ for
$i\in S\setminus C$, and write $h=\sum_{i\in S}\xi_i$.  Substituting
the mean of $Y_{ij}$ into \eqref{eq:gpt-sparse-local} gives
\begin{equation}\label{eq:gpt-sparse-means}
    u_i=
    \begin{cases}
       (\xi_i h-1)/(\ell-1),&i\in S\cap C,\\
       0,&i\in S\setminus C.
    \end{cases}
\end{equation}
In particular, every $u_i\in[-1,1]$.
Choose $\tau\in\{\pm1\}$ to be the most frequent sign among the
nonzero $\xi_i$, choosing either sign in a tie (including when
$S\cap C=\varnothing$). Call $i$ an error if $\xi_i\ne\tau$, and let
$t$ be the number of errors. Each error has $u_i\le0$ by
\eqref{eq:gpt-sparse-means}, since either $\xi_i=0$ or $\xi_i h\le0$.
The $B$ ``good'' candidates have $t=0$ and $u_i=1$ for every $i$.

\paragraph{The planted case.}
For a good $v$, we have the expansion
\[
    F_v-1
      =\sum_{\varnothing\ne I\subseteq S}
          \prod_{i\in I}\bigl(p_d(T_i(v))-1\bigr).
\]
By \eqref{eq:gpt-sparse-product} and \Cref{lem:gpt-sparse-gate}, each
summand has $L^2$ norm at most $\eta^{|I|}$. Thus
$\|F_v-1\|_{2,\mathbb P_x}\le(1+\eta)^\ell-1$.
For a candidate $v$ with $t\ge1$ errors, the same bounds give
$\|F_v\|_{2,\mathbb P_x}\le\eta^t(1+\eta)^{\ell-t}$.

There are at most $B\binom{\ell}{t}(2n+1)^t$ candidates with $t$ errors.
Indeed, any such candidate can be repaired by flipping its incorrect
inside signs and replacing its outside vertices by distinct vertices
of $C\setminus S$ with signs aligned with $\tau\sigma$. There are
enough replacement vertices since $k\ge\ell$. Conversely, starting
from a good vector, choose $t$ of its vertices and, for each,
either flip its sign or replace it by a signed outside vertex. This
gives at most $2n+1$ choices per selected vertex.

Using the triangle inequality in \eqref{eq:gpt-sparse-polynomial} and
then the binomial theorem, we obtain
\begin{align*}
    \|f-1\|_{2,\mathbb P_x}
    &\le (1+\eta)^\ell-1+
    \sum_{t=1}^{\ell}\binom{\ell}{t}(2n+1)^t\eta^t(1+\eta)^{\ell-t}\\
    &= (1+(2n+2)\eta)^\ell-1\le 5n^{-2}.
\end{align*}
The last inequality uses $\ell(2n+2)\eta\le(5/2)n^{-2}$ for $n\ge4$
and $e^z-1\le2z$ for $0\le z\le1$.

\paragraph{The null case and conclusion.}
Under $\mathbb Q$, all the means $u_i$ are zero, so \eqref{eq:gpt-sparse-product} and \Cref{lem:gpt-sparse-gate} give
$\|F_v\|_{2,\mathbb Q}\le\eta^\ell$. As
$|\mathcal V_\ell|=2^\ell\binom n\ell$ and $B\ge1$,
\[
    \|f\|_{2,\mathbb Q}
       \le\frac{2^\ell\binom n\ell}{B}\eta^\ell
       \le(2n\eta)^\ell=(2n^{-3})^\ell\le n^{-2},
\]
where $\ell\ge2$.
The planted bound is uniform in $x$ and thus also holds for every
mixture after averaging its square.  The difference of means is at
least $1-11n^{-2}$, while both variances are at most $100n^{-4}$.
This proves \Cref{thm:gpt-sparse}.

\section{Tensor PCA}
\label{app:gpt-tensor}

\begingroup
\newcommand{\appCdelete}[1]{{\color{red}\leavevmode\hbox{%
  \sbox0{#1}\rlap{\raisebox{.5ex}{\rule{\wd0}{.45pt}}}\usebox0}}}
We consider the tensor PCA model introduced by
Montanari and Richard~\cite{montanari2014tensor}, and studied further
in e.g.~\cite{hopkins2015tensor,kikuchi,das2026langevin}.
Fix an integer tensor order $p\ge3$. For a signal strength $\beta>0$
and an arbitrary unit vector $x\in S^{n-1}$, we observe a tensor $Y=(Y_{i_1,\ldots,i_p})$ with one real-valued entry for every
ordered tuple $(i_1,\ldots,i_p)\in[n]^p$:
\begin{equation}\label{eq:gpt-tensor-model}
    \begin{aligned}
        \mathbb Q:\quad &Y_{i_1,\ldots,i_p}=G_{i_1,\ldots,i_p},\\
        \mathbb P_x:\quad &Y_{i_1,\ldots,i_p}
            =\beta n^{p/2}x_{i_1}\cdots x_{i_p}+G_{i_1,\ldots,i_p}.
    \end{aligned}
\end{equation}
Here all $n^p$ entries $G_{i_1,\ldots,i_p}$ are independent
$\mathcal{N}(0,1)$ variables, including entries with repeated indices
and distinct permutations of the same indices.
The planted law may use any distribution over $S^{n-1}$ for $x$, independently of
the noise. For a vector $z\in\mathbb R^n$,
we write $z^{\otimes p}$ for the rank-one tensor defined entrywise by
\[
    (z^{\otimes p})_{i_1,\ldots,i_p}=z_{i_1}\cdots z_{i_p}.
\]
Thus the planted model can also be written $Y=\beta n^{p/2}x^{\otimes p}+G$. Throughout, $C_p$ denotes a positive constant depending only on $p$, which may change from line to line.

\begin{theorem}\label{thm:gpt-tensor}
Let $D=D_n$ be a positive integer with $D\to\infty$ and $D\le n$.
For any fixed integer tensor order $p \ge 3$ there is a constant $C_p$ such that if
\begin{equation}\label{eq:gpt-tensor-signal}
    \beta\ge C_p n^{-p/4}D^{-(p-2)/4},
\end{equation}
then there is a polynomial $f$ in the observations
\eqref{eq:gpt-tensor-model}, of degree at most $D$, satisfying
\begin{equation}\label{eq:gpt-tensor-conclusion}
    \mathbb E_{\mathbb Q}f^2=o(1),
    \qquad
    \sup_{x\in S^{n-1}}\mathbb E_{\mathbb P_x}(f-1)^2=o(1).
\end{equation}
Its coefficients depend only on $n,p,D,\beta$.  In particular, $f$
strongly separates $\mathbb Q$ from any mixture of the planted laws.
\end{theorem}

The signal threshold in \eqref{eq:gpt-tensor-signal}
is optimal up to a constant depending only on $p$, matching the low-degree lower bound of~\cite[Theorem~3.3(i)]{ld-notes} (see also~\cite{kunisky2024cumulants,fu2026estimation} for the estimation question). Under the degree--runtime correspondence discussed in the introduction,
this signal scaling also matches the best known tradeoff between signal strength and runtime~\cite{bhattiprolu2017tensor,kikuchi,li2025smooth,kothari2026smooth}.

\begin{remark}[Proof strategy and relation to prior work]
A popular algorithm that achieves the desired tradeoff is the \emph{Kikuchi spectral method}, which detects the spike using the leading eigenvalue of a certain \emph{Kikuchi matrix} built from the input tensor~\cite{kikuchi,kothari2026smooth}. In light of \Cref{spectral-main-thm} from the main text, a natural strategy would be to approximate this spectral method using a polynomial. This appears nontrivial because that theorem requires a well-separated leading eigenvalue under the planted law, whereas the signal component of the Kikuchi matrix has vanishing gaps between its eigenvalues as the level grows~\cite[Section~5.1]{kikuchi}. The proof below does not use Kikuchi matrices.

Some alternative algorithms directly analyze certain polynomials derived from weighted hypergraph counts, and in fact these already imply strong separation in some regimes: \cite[Theorem~C.1]{ding2020selfavoiding} gives strong separation
at the degree--signal tradeoff in~\eqref{eq:gpt-tensor-signal} up to logarithmic
factors for $D=n^\delta$ with fixed $0<\delta<1/2$, and \cite[Proposition~2.5]{li2025smooth} obtains strong separation at $\beta=c n^{-p/4}$ for
every fixed $c>0$, with degree tending to infinity arbitrarily slowly. The proof below handles the missing regime $D\ge\sqrt n$ by constructing a somewhat different polynomial, motivated in the next section.
\end{remark}
\endgroup

\subsection{Construction of the Polynomial}
\label{sec:gpt-tensor-construction}

We look for a polynomial of the form
\[
    f(Y)=\mathbb E_u h\bigl(\langle Y,u^{\otimes p}\rangle\bigr),
    \qquad u\text{ uniform on }S^{n-1},
\]
where $h$ is a univariate polynomial to be chosen. The scalar
$\langle Y,u^{\otimes p}\rangle$ measures the signal in direction $u$.
Averaging over the sphere treats all possible spike directions equally
and gives a polynomial in $Y$ with deterministic coefficients. We use the
entrywise inner product and its associated Hilbert--Schmidt norm, so that
\[
    \langle U,V\rangle
       =\sum_{i_1,\ldots,i_p=1}^n U_{i_1,\ldots,i_p}V_{i_1,\ldots,i_p},
    \qquad \|U\|_{\mathrm{HS}}^2=\langle U,U\rangle.
\]

For each fixed $u$, the projection $\langle G,u^{\otimes p}\rangle$
is standard Gaussian since $\|u^{\otimes p}\|_{\mathrm{HS}}=1$.
This makes the Hermite polynomials a natural choice for $h$, since they are orthogonal with respect to Gaussian measure. In
particular, if $Z\sim \mathcal{N}(0,1)$, then the generating function
\begin{equation}\label{eq:hermite-gf}
\exp(tz-t^2/2)=\sum_{d\ge0}\operatorname{He}_d(z)t^d/d!
\end{equation}
gives
$\mathbb E\operatorname{He}_d(Z+a)=a^d$. Thus for $d\ge1$ the
$d$th Hermite polynomial has mean zero under the null, while under
the planted law its mean is $(\beta n^{p/2})^d\langle u,x\rangle^{pd}$.

When $p$ is odd, averaging an odd-degree Hermite polynomial over $u$
gives zero by symmetry. We therefore use only positive even degrees $d$
throughout the rest of this section, for either parity of $p$.

To normalize the planted mean, write the signal tensor as $\mu=\rho x^{\otimes p}$, where
\begin{equation}\label{eq:gpt-tensor-normalization}
    \rho=\beta n^{p/2},
    \qquad
    s_d=\mathbb E_u u_1^{pd}
       =\frac{(pd-1)!!}{\prod_{a=0}^{pd/2-1}(n+2a)}.
\end{equation}
To see the moment formula, write a standard Gaussian vector as $g=Ru$,
where $R=\|g\|$ is independent of its uniform direction $u$. Then
$s_d=\mathbb E g_1^{pd}/\mathbb E R^{pd}$, and the numerator and denominator follow from $g_1\sim \mathcal{N}(0,1)$
and $R^2\sim\chi^2_n$, respectively (see also~\cite[Section~3]{vignat2008wick}).
By rotation invariance, $\mathbb E_u \rho^d\langle u,x\rangle^{pd} = \rho^d s_d$ for every unit vector $x$. Hence the polynomial
\begin{equation}\label{eq:gpt-tensor-base}
    F_d(Y)=\frac1{\rho^d s_d}
        \mathbb E_u\operatorname{He}_d(\langle Y,u^{\otimes p}\rangle)
\end{equation}
has mean zero under the null and mean one under every planted law.

Given the degree budget $D$, set $m=2\lfloor D/4\rfloor$. We will see that $F_m$ also has small null variance.
The remaining difficulty is the planted variance. To control it, we
take a signed linear combination of normalized Hermite polynomials at
nearby degrees. We choose the weights to sum to one, preserving the
planted mean, and to cancel the first $k$ nonconstant Hermite
components of $f(\mu+G)$ as a polynomial in the Gaussian noise $G$.
Only the higher orders then contribute to the planted variance.
We use the even degrees $m,m+2,\ldots,m+2L$, with
\begin{equation}\label{eq:gpt-tensor-parameters}
    \begin{gathered}
    k=\left\lfloor\frac{m}{p+2}\right\rfloor,
    \quad J=\lfloor pk/2\rfloor,\quad L=J+k,\\
    d_i=m+2i\ (0\le i\le L),\quad M=m+2L.
    \end{gathered}
\end{equation}
For sufficiently large $n$, we have $1\le k<m$, $L\le m/2$, and $M\le2m\le D\le n$. For the weights, define
\[
    A_j(z)=\prod_{h=1}^j(pz-(2h-1)),\qquad A_0(z)=1,
    \qquad B_k(z)=A_J(z),
\]
and set
\begin{equation}\label{eq:gpt-tensor-weights}
    w_i=\frac{B_k(d_i)}{B_k(0)}
          \prod_{\substack{0\le h\le L\\h\ne i}}
                \frac{-d_h}{d_i-d_h}.
\end{equation}
With these weights, our choice of $h$ is
\[
    h(z)=\sum_{i=0}^L \frac{w_i}{\rho^{d_i}s_{d_i}}
                             \operatorname{He}_{d_i}(z),
\]
so the resulting polynomial is
\begin{equation}\label{eq:gpt-tensor-polynomial}
    f(Y)=\sum_{i=0}^L w_i F_{d_i}(Y).
\end{equation}
Lemma~\ref{lem:gpt-tensor-cancellation} below verifies that these
weights preserve the mean and cancel the first $k$ nonconstant
Hermite components. The degree is at most $M\le D$.

\subsection{Proof of Strong Separation}
\label{sec:gpt-tensor-separation}

\paragraph{The null second moment.}
For jointly standard normal $Z,Z'$ with correlation $a$, the Gaussian moment
generating function gives
\[
    \mathbb E\!\left[e^{tZ-t^2/2}e^{sZ'-s^2/2}\right]=e^{ats}.
\]
Comparing coefficients of $t^ds^d$ using the Hermite generating function~\eqref{eq:hermite-gf} gives
$\mathbb E[\operatorname{He}_d(Z)\operatorname{He}_d(Z')]=d!a^d$.
Since
$\langle u^{\otimes p},(u')^{\otimes p}\rangle
=\langle u,u'\rangle^p$, rotation invariance gives
\begin{equation}\label{eq:gpt-tensor-base-moments}
    \mathbb EF_d(G)=0,
    \qquad \mathbb EF_d(G)^2=\frac{d!}{\rho^{2d}s_d}.
\end{equation}
For $d\le n$, using $d!\le d^d$ and
$(pd-1)!!\ge(pd/2)!\ge\bigl(pd/(2e)\bigr)^{pd/2}$ yields
\begin{equation}\label{eq:gpt-tensor-null-base}
    \mathbb EF_d(G)^2
      \le\left(\frac{C_p n^{p/2}}{\rho^2d^{p/2-1}}\right)^d.
\end{equation}

To pass from $F_d$ to $f$, we need to control the total absolute
weight $W:=\sum_{i=0}^L|w_i|$ in \eqref{eq:gpt-tensor-polynomial}.
From \eqref{eq:gpt-tensor-weights}, use
$|B_k(0)|=(2J-1)!!\ge(J/e)^J$ and
$|B_k(d_i)|\le(pM)^J$. Since $d_h\le M$ and $d_i-d_h=2(i-h)$, we have
\[
    \sum_{i=0}^L\left|\prod_{\substack{0\le h\le L\\h\ne i}}
                         \frac{-d_h}{d_i-d_h}\right|
       \le\sum_{i=0}^L\frac{M^L}{2^L i!(L-i)!}
       =\frac{M^L}{L!}\le(eM/L)^L.
\]
As $J\ge pk/3$, $L\ge k$, and $M\le2m$, multiplying these bounds yields
\begin{equation}\label{eq:gpt-tensor-weight-bound}
    W\le(epM/J)^J(eM/L)^L
       \le(6em/k)^{J+L}\le(6em/k)^{(p+1)k}.
\end{equation}
Since $m/k\to p+2$, there is a constant $K_p\ge1$ depending only on $p$ such that
\begin{equation}\label{eq:gpt-tensor-log-weight}
    W\le K_p^k.
\end{equation}

Set
\begin{equation}\label{eq:gpt-tensor-b}
    B=\frac{n^{p/2}}{\rho^2m^{p/2-1}}.
\end{equation}
Since $D=(2+o(1))m$ and $\rho=\beta n^{p/2}$, the signal assumption
\eqref{eq:gpt-tensor-signal} implies $B$ can be made smaller than any prescribed positive constant depending only on $p$ by taking the constant in \eqref{eq:gpt-tensor-signal} sufficiently large.
Choose that constant so that $K_p^2 C_pB\le1/2$. Then
\eqref{eq:gpt-tensor-null-base} and $d_i\ge m$ give
$\mathbb EF_{d_i}(G)^2\le(C_pB)^m$ for every $i$.
The triangle inequality therefore yields
\[
    \mathbb E_{\mathbb Q}f(Y)^2\le W^2(C_pB)^m\le(K_p^2C_pB)^m\le2^{-m}=o(1).
\]
This proves the null bound in \eqref{eq:gpt-tensor-conclusion}.

\paragraph{The planted second moment.}
Fix a unit vector $x$ and write $\mu=\rho x^{\otimes p}$. We now need to
bound
\[
    \mathbb E_{\mathbb P_x}(f(Y)-1)^2
       =\mathbb E_G(f(\mu+G)-1)^2.
\]
To compute this second moment, consider the Hermite expansion of $H(\mu+G)$
for a polynomial $H$ of degree at most $M$. For a multi-index
$\gamma=(\gamma_I)_{I\in[n]^p}$ of nonnegative integers, write
$|\gamma|=\sum_I\gamma_I$, $\gamma!=\prod_I\gamma_I!$, and
$\operatorname{He}_\gamma(G)=\prod_I\operatorname{He}_{\gamma_I}(G_I)$.
The coefficient of the orthonormal basis element
$\operatorname{He}_\gamma/\sqrt{\gamma!}$ is
\[
    c_\gamma
      =\frac{\mathbb E[H(\mu+G)\operatorname{He}_\gamma(G)]}{\sqrt{\gamma!}}
      =\frac{\mathbb E[\partial^\gamma H(\mu+G)]}{\sqrt{\gamma!}},
\]
where the last equality follows by Gaussian integration by parts
$\gamma_I$ times in each coordinate $I$. This identity is the polynomial
case of Stroock's formula~\cite{stroock1987homogeneous}.

By Parseval's identity, $\mathbb E[H(\mu+G)^2]=\sum_{|\gamma|\le M}c_\gamma^2$.
To group the terms by $r=|\gamma|$, let $\nabla^r H(U)$ be the tensor of
ordered $r$th partial derivatives, with $\nabla^0H=H$:
\[
    (\nabla^rH(U))_{I_1,\ldots,I_r}
       =\frac{\partial^rH(U)}{\partial U_{I_1}\cdots\partial U_{I_r}},
       \qquad I_1,\ldots,I_r\in[n]^p.
\]
Expanding the $r$ tuples $I_1,\ldots,I_r$ identifies this with an
order-$pr$ tensor. Each derivative $\partial^\gamma H$ with $|\gamma|=r$
occurs in $r!/\gamma!$ entries, one for each ordering of its coordinate
indices. Thus
\begin{equation}\label{eq:gpt-tensor-chaos}
    \mathbb EH(\mu+G)^2
       =\sum_{r=0}^M\frac1{r!}
                    \|\mathbb E\nabla^rH(\mu+G)\|_{\mathrm{HS}}^2.
\end{equation}
For $H=f-1$, the constant coefficient is
\[
    c_0=\mathbb E[f(\mu+G)-1]=\sum_{i=0}^Lw_i-1,
\]
since $\mathbb E F_{d_i}(\mu+G)=1$ for every $i$. Substituting in
\eqref{eq:gpt-tensor-chaos} gives
\begin{equation}\label{eq:gpt-tensor-planted-decomposition}
    \mathbb E(f(\mu+G)-1)^2
       =\left(\sum_{i=0}^Lw_i-1\right)^2
        +\sum_{r=1}^M\frac1{r!}
                  \left\|\sum_{i=0}^Lw_i
                        \mathbb E\nabla^rF_{d_i}(\mu+G)
                  \right\|_{\mathrm{HS}}^2.
\end{equation}
Thus our task is to show that the weights $w_i$ sum to one, cancel the
terms with $1\le r\le k$, and leave a small contribution from
$r>k$.

\paragraph{Spherical derivatives.}
To analyze the coefficients in
\eqref{eq:gpt-tensor-planted-decomposition}, we compute the expected
derivatives of $F_d$. For $1\le r\le d$, write
$(d)_r=d(d-1)\cdots(d-r+1)$. Differentiating \eqref{eq:hermite-gf} $r$ times in $z$ and comparing
coefficients gives $\operatorname{He}_d^{(r)}=(d)_r\operatorname{He}_{d-r}$.
We also have $\mathbb E\operatorname{He}_{d-r}(Z+a)=a^{d-r}$ for
$Z\sim \mathcal{N}(0,1)$. Differentiating
\eqref{eq:gpt-tensor-base} and taking the Gaussian expectation gives
\[
    \mathbb E\nabla^rF_d(\mu+G)
      =\frac{(d)_r}{\rho^rs_d}
             \mathbb E_u u^{\otimes pr}\langle u,x\rangle^{p(d-r)}.
\]
As in \eqref{eq:gpt-tensor-normalization}, write $g=Ru$ where $g$ is a standard Gaussian vector and $R = \|g\|$ is independent from $u$. The numerator
and denominator below are moments of the same total degree $pd$, so the
factor $\mathbb E R^{pd}$ cancels:
\[
    \frac{\mathbb E_u u^{\otimes pr}\langle u,x\rangle^{p(d-r)}}{s_d}
      =\frac{\mathbb E_g g^{\otimes pr}\langle g,x\rangle^{p(d-r)}}
             {\mathbb E_g\langle g,x\rangle^{pd}}.
\]
Write $g=Zx+v$, where $Z=\langle g,x\rangle$ is standard normal and
$v=g-Zx$ is an independent centered Gaussian vector with covariance
$P=I-xx^{\intercal}$. For indices $i_1,\ldots,i_{pr}\in[n]$, the
corresponding entry of $g^{\otimes pr}$ is
$\prod_{a=1}^{pr}(Zx_{i_a}+v_{i_a})$.
In expanding this product, terms with an odd number of $v$ factors have
zero expectation. Group the remaining terms by the number $2h$ of $v$
factors. Their common power of $Z$ is $Z^{pr-2h}$, and their other
factors give the tensor
\[
    (T_{r,h}(x))_{i_1,\ldots,i_{pr}}
      =\sum_{\substack{S\subseteq[pr]\\ |S|=2h}}
         \left(\prod_{a\notin S}x_{i_a}\right)
         \mathbb E_v\!\left[\prod_{a\in S}v_{i_a}\right].
\]
For example, $T_{r,0}(x)=x^{\otimes pr}$. For $h=1$ we choose two
factors from which to take $v$, so
\[
    (T_{r,1}(x))_{i_1,\ldots,i_{pr}}
      =\sum_{1\le a<b\le pr}P_{i_a i_b}
                     \prod_{c\notin\{a,b\}}x_{i_c}.
\]
Set $T_{0,0}=1$. These tensors depend on $r,h,x$ but are the same for
every $d$, which will let us cancel low-order derivatives across degrees.

\begin{lemma}\label{lem:gpt-tensor-derivatives}
For even $d$, $1\le r\le d$, and $\mu=\rho x^{\otimes p}$ with $\|x\|=1$,
\begin{equation}\label{eq:gpt-tensor-derivatives}
    \mathbb E\nabla^rF_d(\mu+G)
       =\frac{(d)_r}{\rho^r}
             \sum_{h=0}^{\lfloor pr/2\rfloor}\frac{T_{r,h}(x)}{A_h(d)}.
\end{equation}
The tensors $T_{r,h}(x)$ are orthogonal for different $h$, and
\begin{equation}\label{eq:gpt-tensor-tensor-norm}
    \|T_{r,h}(x)\|_{\mathrm{HS}}^2
       =\binom{pr}{2h}(2h-1)!!
                     \prod_{a=0}^{h-1}(n-1+2a).
\end{equation}
Empty products and $(-1)!!$ equal one.
\end{lemma}

\begin{proof}
Multiplying the product expansion above by
$\langle g,x\rangle^{p(d-r)}=Z^{p(d-r)}$ gives the power $Z^{pd-2h}$
in every term with $2h$ factors from $v$. Since $Z$ and $v$ are independent,
the coefficient of $T_{r,h}(x)$ in the normalized spherical moment is
\[
    \frac{\mathbb E Z^{pd-2h}}{\mathbb E Z^{pd}}
      =\frac{(pd-2h-1)!!}{(pd-1)!!}=\frac1{A_h(d)}.
\]
This proves \eqref{eq:gpt-tensor-derivatives}.

To compute the norms, use an orthonormal basis with $x=e_1$. Then
$v=(0,z)$ with $z$ standard Gaussian in $\mathbb R^{n-1}$. The summand
indexed by $S$ in the definition of $T_{r,h}(x)$ can be nonzero only
when $i_a>1$ for $a\in S$ and $i_a=1$ for $a\notin S$. Thus distinct
sets $S$ have disjoint supports, proving in particular the orthogonality
for different $h$. For a fixed $S$ the entries on this support are
those of $\mathbb E z^{\otimes 2h}$. With $z'$ an independent copy of
$z$, their squared norm is
\[
    \|\mathbb E z^{\otimes 2h}\|_{\mathrm{HS}}^2
       =\mathbb E_{z,z'}\langle z,z'\rangle^{2h}
       =(2h-1)!!\mathbb E\|z\|^{2h}
       =(2h-1)!!\prod_{a=0}^{h-1}(n-1+2a).
\]
Here $\langle z,z'\rangle$ conditional on $z$ is $\mathcal{N}(0,\|z\|^2)$,
and $\|z\|^2\sim\chi^2_{n-1}$. Summing over the $\binom{pr}{2h}$
choices of $S$ gives \eqref{eq:gpt-tensor-tensor-norm}.
\end{proof}

\paragraph{Cancelling the low orders.}
For $r\le k$, the derivative formula reduces the desired
cancellation to weighted sums of $(d_i)_r/A_h(d_i)$ with
$h\le\lfloor pr/2\rfloor$. The factor $B_k=A_J$ in the weights clears all
these denominators, so Lagrange interpolation can make each sum
vanish while preserving the mean.

\begin{lemma}\label{lem:gpt-tensor-cancellation}
The polynomial $f$ in \eqref{eq:gpt-tensor-polynomial} satisfies, for every
unit vector $x$,
\begin{equation}\label{eq:gpt-tensor-cancellation}
    \sum_{i=0}^Lw_i=1,
    \qquad
    \mathbb E\nabla^rf(\rho x^{\otimes p}+G)=0
                       \quad(1\le r\le k).
\end{equation}
\end{lemma}

\begin{proof}
For every polynomial $P$ of degree at most $L$, Lagrange interpolation
at $d_0,\ldots,d_L$, evaluated at zero, gives
\begin{equation}\label{eq:gpt-tensor-interpolation}
    \sum_i w_i\frac{P(d_i)}{B_k(d_i)}=\frac{P(0)}{B_k(0)}.
\end{equation}
Take $P=B_k$ to obtain $\sum_iw_i=1$.
For $1\le r\le k$ and $h\le\lfloor pr/2\rfloor$, the expression
$P(z)=(z)_rB_k(z)/A_h(z)$ is a polynomial: $h\le J$, so $A_h$
divides $B_k$. Its degree is $r+J-h\le L$ and $P(0)=0$.
Thus \eqref{eq:gpt-tensor-interpolation} cancels each coefficient in
\eqref{eq:gpt-tensor-derivatives}, proving the derivative identities.
\end{proof}

Applying \Cref{lem:gpt-tensor-cancellation} to
\eqref{eq:gpt-tensor-planted-decomposition}, the terms of orders
$0,\ldots,k$ vanish exactly. Therefore
\begin{equation}\label{eq:gpt-tensor-planted-sum}
    \mathbb E(f(\mu+G)-1)^2
       =\sum_{r=k+1}^M\frac1{r!}
                  \left\|\sum_{i=0}^Lw_i
                        \mathbb E\nabla^rF_{d_i}(\mu+G)
                  \right\|_{\mathrm{HS}}^2.
\end{equation}

\paragraph{Bounding the remaining derivatives.}
It remains to bound the terms with $r>k$ in
\eqref{eq:gpt-tensor-planted-sum}. We will use the triangle inequality
together with the weight bound \eqref{eq:gpt-tensor-weight-bound}.
For this, we first bound the squared norm of each expected derivative
using the same spherical formula.

\begin{lemma}\label{lem:gpt-tensor-derivative-bound}
For even $d\le n$, $1\le r\le d$, and $\mu=\rho x^{\otimes p}$ with $\|x\|=1$,
\begin{equation}\label{eq:gpt-tensor-derivative-bound}
    \frac1{r!}\|\mathbb E\nabla^rF_d(\mu+G)\|_{\mathrm{HS}}^2
       \le\left[C_p\left(\frac{d^2}{r\rho^2}
               +\frac{n^{p/2} r^{p/2-1}}{\rho^2d^{p-2}}\right)\right]^r.
\end{equation}
\end{lemma}

\begin{proof}
For $0\le h\le pd/2$, the factors in $A_h(d)$ are the first $h$
terms of the decreasing sequence $pd-1,pd-3,\ldots,1$.
Their geometric mean is at least the geometric mean of the full
sequence.  Since
$A_{pd/2}(d)=(pd-1)!!\ge\bigl(pd/(2e)\bigr)^{pd/2}$, this gives
$A_h(d)\ge\bigl(pd/(2e)\bigr)^h$.
Combining this estimate, $(d)_r\le d^r$, and the orthogonality in
\Cref{lem:gpt-tensor-derivatives} yields
\begin{equation}\label{eq:gpt-tensor-derivative-sum}
    \|\mathbb E\nabla^rF_d(\mu+G)\|_{\mathrm{HS}}^2
       \le\frac{d^{2r}}{\rho^{2r}}
          \sum_{h=0}^{\lfloor pr/2\rfloor}\binom{pr}{2h}(2h-1)!!
             \prod_{a=0}^{h-1}(n-1+2a)(C_p/d)^{2h}.
\end{equation}
For either parity of $pr$,
\[
    \binom{pr}{2h}(2h-1)!!
      =\frac1{2^h h!}\prod_{b=0}^{h-1}(pr-2b)(pr-2b-1)
      \le\binom{\lfloor pr/2\rfloor}{h}(pr)^h,
\]
since one factor in each pair equals $2(\lfloor pr/2\rfloor-b)$
and the other is at most $pr$.
Also, $\prod_{a=0}^{h-1}(n-1+2a)\le((1+p)n)^h$ because $r\le d\le n$.
Thus the sum in \eqref{eq:gpt-tensor-derivative-sum} is at most
$(1+C_pnr/d^2)^{\lfloor pr/2\rfloor}\le(1+C_pnr/d^2)^{pr/2}$.
Divide by $r!\ge(r/e)^r$ and use
$(1+t)^{p/2}\le2^{p/2-1}(1+t^{p/2})$ to obtain
\eqref{eq:gpt-tensor-derivative-bound}.
\end{proof}

\paragraph{Completing the planted bound.}
Set
\begin{equation}\label{eq:gpt-tensor-a}
    A=\frac{m^2}{\rho^2},
\end{equation}
and recall $B$ from \eqref{eq:gpt-tensor-b}. For $r\le d_i$, the
bounds $m\le d_i\le2m$ and
\Cref{lem:gpt-tensor-derivative-bound} imply
\[
    \frac1{r!}\|\mathbb E\nabla^rF_{d_i}(\mu+G)\|_{\mathrm{HS}}^2
        \le[C_p(A/r+B)]^r.
\]
Derivatives with $r>d_i$ are zero. The triangle inequality in
\eqref{eq:gpt-tensor-planted-sum} now gives
\begin{equation}\label{eq:gpt-tensor-planted-tail}
    \mathbb E(f(\mu+G)-1)^2
       \le W^2\sum_{r=k+1}^M[C_p(A/r+B)]^r
       \le W^2\frac{\tau^{k+1}}{1-\tau},
    \qquad \tau=C_p\left(\frac{A}{k+1}+B\right),
\end{equation}
provided $\tau<1$.

By the definitions of $A,B$ and $k$,
\[
    \frac{A}{(k+1)B}
       =\frac{m}{k+1}\left(\frac mn\right)^{p/2}\le p+2.
\]
Thus $\tau\le C_p(p+3)B$. Increasing the constant in
\eqref{eq:gpt-tensor-signal} if necessary, we have $K_p^2\tau\le1/2$.
Using $W\le K_p^k$ and $\tau\le1/2$ in
\eqref{eq:gpt-tensor-planted-tail} gives
\[
    \mathbb E(f(\mu+G)-1)^2
       \le (K_p^2\tau)^k\frac{\tau}{1-\tau}\le2^{-k}=o(1).
\]
This proves the planted bound in \eqref{eq:gpt-tensor-conclusion}. The planted bound is uniform in $x$, so \eqref{eq:gpt-tensor-conclusion}
also gives strong separation from any mixture of the planted laws. This completes the proof of
\Cref{thm:gpt-tensor}.